\documentclass[twocolumn,floatfix,eqsecnum,superscriptaddress]{revtex4-2}
\usepackage{graphicx}
\usepackage{amsmath}
\usepackage{amssymb}
\usepackage{bm}
\usepackage{hyperref}

\begin{document}

\title{Random-matrix theory of vortex stability in a chaotic Bose-Einstein condensate}

\author{Isidora Araya Day}
\affiliation{Donostia International Physics Center, P. Manuel de Lardizabal 4, 20018 Donostia-San Sebastian, Spain}
\author{C. W. J. Beenakker}
\affiliation{Instituut-Lorentz, Universiteit Leiden, P.O. Box 9506, 2300 RA Leiden, The Netherlands}

\date{December 2026}

\begin{abstract}
A vortex in a superfluid condensate can become dynamically unstable when the vortex-core precession mode couples to low-frequency phonon modes. The coupling is described by the bosonic Bogoliubov-de Gennes Hamiltonian ${\cal H}_{\rm BdG}$, which unlike its fermionic counterpart is non-Hermitian: ${\cal H}_{\rm BdG}^\dagger=\sigma_z{\cal H}_{\rm BdG}\sigma_z\neq{\cal H}_{\rm BdG}$. The vortex instability proceeds via a socalled Krein collision, where two modes of real energy and opposite pseudonorm $\langle\psi|\sigma_z|\psi\rangle=\pm 1$ merge and split into a pair of modes of complex energy and zero pseudonorm $\langle\psi|\sigma_z|\psi\rangle=0$. We develop a statistical theory for these processes, within the context of random-matrix theory (RMT), where the bath of phonon modes in an irregularly shaped trap is modeled by the Gaussian ensemble of a chaotic quantum system. For a phonon spectrum with the statistics of the Gaussian unitary ensemble, the probability that the vortex is dynamically unstable equals $\operatorname{erf}(\pi w/\delta_+)$, with $w$ the root-mean-square coupling matrix element and $\delta_+$ the mean spacing of the phonon levels. We calculate the probability distribution of the decay rate $\gamma$ of an unstable vortex (the imaginary part of the complex energy), and prove a sum rule which implies that the mean of $\gamma$, including stable vortices with $\gamma=0$, equals the golden-rule value $\pi w^2/\delta_+$ at any coupling strength. The RMT results are compared with a model calculation of a superfluid vortex in an irregularly shaped trapping potential.
\end{abstract}

\maketitle

\section{Introduction}

Quantized vortices are signatures of a macroscopic quantum state in both fermionic superconductors and bosonic superfluids. While the quantized phase winding of these topological defects is the same, their excitation spectrum differs essentially: The Bogoliubov-de Gennes (BdG) Hamiltonian which governs the spectrum is Hermitian for fermions but not for bosons \cite{Bog47,Pit61}. In the bosonic case the excitation energy may thus become complex, signaling a dynamical instability of the vortex \cite{Fet01,Fet09}.

A dilute Bose-Einstein condensate in a harmonic trap has a regular phonon spectrum, without eigenvalue repulsion. This changes if the trap has an irregular shape and acquires the Wigner-Dyson spectrum of a chaotic quantum system \cite{Fli99,Zha04,Fei07,Hai08,Erm15,Ray15}. In the superconducting context the methods of random-matrix theory (RMT) have been used to describe the level repulsion in a vortex core \cite{Sko98,Bre99,Iva99}. Here we study the bosonic counterpart, by developing a statistical theory of the dynamical instability of a superfluid vortex in a chaotic sea of phonon modes.

The instability mechanism is the hybridization of two modes with an opposite sign of the pseudo-norm $\langle\psi|\sigma_z|\psi\rangle$ (opposite Krein signature) \cite{Kap04,Mid10,Kol12,Kap13}. Such modes attract rather than repel: Two isolated modes merge on the real axis when their coupling matrix element exceeds half their energy separation, and then split into a pair of complex conjugate eigenvalues $\omega_0\pm i\gamma$. The mode with eigenvalue $\omega_0+i\gamma$ grows in time $\propto e^{\gamma t/\hbar}$, which is the dynamical instability. For the vortex this socalled Krein collision happens between the precession mode of the vortex core and a phonon mode at nearly the same frequency. Whether or not the two modes collide depends sensitively on the position of the phonon levels and on their coupling to the vortex core. In an irregularly shaped trap both vary in an effectively random way from one trap to another, which calls for a statistical description: What is the probability $P_{\rm unstable}$ that a vortex is dynamically unstable, and what is the probability distribution of its decay rate $\gamma$?

We answer these questions in a random-matrix model where a single level of negative pseudo-norm (the vortex mode) is coupled to $N\gg 1$ levels of positive pseudo-norm (the phonon modes). The phonon levels have mean spacing $\delta_+$ and the Wigner-Dyson statistics of the Gaussian orthogonal or unitary ensemble (GOE or GUE, symmetry index $\beta=1$ or $2$), the coupling matrix elements are independent Gaussians of variance $w^2$. In the Hermitian case this is the ``doorway model'' from nuclear physics \cite{Sok97a,Sok97b,Koh10}, where the coupling spreads the special level over many eigenstates but keeps the spectrum real. In the pseudo-Hermitian model the vortex mode either persists as a single real level of negative pseudo-norm, or it leaves the real axis altogether.

For a given symmetry index $\beta$ the model has a single dimensionless parameter, the coupling strength $\xi=\pi w/\delta_+$. Equivalently, $\xi^2/\pi=\Gamma_\ast/\delta_+$ is the ratio of the golden-rule width $\Gamma_\ast=\pi w^2/\delta_+$ of the vortex mode and the phonon level spacing. Our main results are the following.

Firstly, the probability that the vortex is unstable has the simple form $P_{\rm unstable}=\operatorname{erf}(\xi)$ for $\beta=2$ (and a somewhat lengthier expression for $\beta=1$). It rises linearly for weak coupling, when only the nearest phonon level can collide with the vortex mode, and it approaches unity with a Gaussian tail $\propto e^{-\beta\xi^2/2}$ for strong coupling. We obtain this result by a mapping onto a problem of chaotic scattering: The Krein signature is governed by the delay time of a wave reflected from a chaotic cavity \cite{Bro97,Sav01}.

Secondly, we calculate the probability distribution $\Pi(\gamma)$ of the decay rate of an unstable vortex. For $\beta=2$ it is the difference of two Gaussians of variance $w^2/2$, centered at $\pm\Gamma_\ast$, which describes the crossover from a Rayleigh distribution at weak coupling to a narrow Gaussian around the golden-rule value at strong coupling.

Thirdly, we prove an exact sum rule for the decay rate, which in the large-$N$ limit implies that the mean decay rate, averaged over both stable ($\gamma=0$) and unstable ($\gamma>0$) vortices, equals $\Gamma_\ast$ for any $\xi$ and $\beta$. The discreteness of the phonon spectrum thus does not change the mean decay rate, it only redistributes it: At weak coupling a small fraction of the vortices is unstable, but those that are decay faster than the golden rule by a factor $1/P_{\rm unstable}$.

To test these predictions we have solved the Gross-Pitaevskii and BdG equations numerically for a vortex in a two-dimensional condensate, confined by a trap with an irregularly shaped boundary. A potential well at the vortex core, optionally surrounded by a ring-shaped tunnel barrier, lifts the precession frequency into the phonon spectrum \cite{Gia20} and allows us to vary the coupling strength between the regimes of weak and strong coupling.

The outline of the paper is as follows. In the next section we summarize the pseudo-Hermitian eigenvalue problem for the excitation spectrum of a superfluid vortex, and the conditions under which the core precession mode is embedded in the phonon spectrum. The random-matrix ensemble is constructed in Sec.\ \ref{sec_RMT}. We calculate the instability probability in Sec.\ \ref{sec_Punstable} and the decay rate distribution in Sec.\ \ref{sec_decay}, in each case checking the analytical result against a numerical diagonalization of the random Hamiltonian. The test on the superfluid vortex model follows in Sec.\ \ref{sec_test}. We conclude in Sec.\ \ref{sec_conclusion}. The appendices contain the derivation of the decay rate distribution (App.\ \ref{app_crossover}), the proof of the sum rule for the mean decay rate (App.\ \ref{app_Egamma}), the details of the effective Hamiltonian for the vortex mode (App.\ \ref{app_reduction}), and details of the calibration of the RMT parameters in the numerical simulations (App.\ \ref{app_calibration}).

\section{Excitation spectrum of a superfluid vortex}

\subsection{Pseudo-Hermitian eigenvalue problem}

The spectral analysis of a vortex in a dilute Bose-Einstein condensate \cite{Fet01,Fet09} starts from a solution of the non-linear Gross-Pitaevskii (GP) equation \cite{Pethick,Pitaevskii} for the order parameter $\Psi$, 
\begin{equation}
\left(-\frac{\hbar^2}{2m}\nabla^2+V(\bm{r})+g|\Psi(\bm{r})|^2\right)\Psi(\bm{r})=\mu\Psi(\bm{r}).\label{GPeqdef}
\end{equation}
The condensate contains $N_0$ atoms of mass $m$ at chemical potential $\mu$, contained by a trap potential $V$, with a repulsive contact interaction of strength $g$. We choose the normalization $\langle\Psi|\Psi\rangle=N_0$, so that $n_0=|\Psi|^2$ is the condensate density and $g$ is independent of $N_0$. The vortex is characterized by the phase winding $\Psi\propto e^{i\nu\theta}$, with integer winding number $\nu$ to ensure a single-valued order parameter. The characteristic size of a vortex core is the healing length $\xi_h=\hbar/\sqrt{2mgn_0}$, with $n_0$ evaluated in the bulk of the condensate, away from the vortex core (typically $\xi_h\lesssim 1\,\mu{\rm m}$).

The excitation spectrum follows from the solution of the Bogoliubov-De Gennes (BdG) eigenvalue problem \cite{Pethick,Pitaevskii} for the linearized perturbation $\delta\Psi=e^{-i\mu t/\hbar}\bigl(ue^{-i\varepsilon t/\hbar}+v^\ast e^{i\varepsilon^\ast t/\hbar}\bigr)$,
\begin{equation}
\begin{split}
&{\cal H}_{\rm BdG}\begin{pmatrix}
u\\
v
\end{pmatrix}=\varepsilon\begin{pmatrix}
u\\
v
\end{pmatrix},\;\;{\cal H}_{\rm BdG}=\begin{pmatrix}
{\cal L}&g\Psi^2\\
-g(\Psi^\ast)^2&-{\cal L}^\ast
\end{pmatrix},\\
&{\cal L}=-(\hbar^2/2m)\nabla^2+V+2g|\Psi|^2-\mu.
\end{split}
\label{HBdGdef}
\end{equation}
We assume a non-rotating trap, so ${\cal L}={\cal L}^\ast$. The two amplitudes are collected in the spinor $\psi=(u,v)^{\rm T}$. The Pauli matrices $\sigma_x$ and $\sigma_z$ act on its two components (the particle and hole degree of freedom). 

The BdG operator ${\cal H}_{\rm BdG}$ is pseudo-Hermitian \cite{Tho61,Col78,Lei19,Fly20,Mas22},
\begin{equation}
{\cal H}_{\rm BdG}=\sigma_z {\cal H}_{\rm BdG}^\dagger\sigma_z,
\end{equation}
and satisfies particle-hole symmetry,
\begin{equation}
{\cal H}_{\rm BdG}=-\sigma_x {\cal H}_{\rm BdG}^\ast\sigma_x.
\end{equation}
As a consequence, the nonzero solutions $\varepsilon\neq 0$ of the eigenvalue equation $\det(\varepsilon-{\cal H}_{\rm BdG})=0$ come in the pair $\{\varepsilon,-\varepsilon\}$ if $\varepsilon$ is real, and in the quartet $\{\varepsilon,\varepsilon^\ast,-\varepsilon,-\varepsilon^\ast\}$ if $\varepsilon$ is complex. The zero eigenvalue $\varepsilon=0$ that results from the broken ${\rm U}(1)$ symmetry of the condensate (a global phase rotation, with eigenvector ${\Psi\choose -\Psi^\ast}$) is generically defective, it has algebraic multiplicity of 2 but there is only a single eigenvector. 

The eigenstates of ${\cal H}_{\rm BdG}$ are orthogonal with the $\sigma_z$ metric (an indefinite metric),
\begin{equation}
\langle\psi_1|\sigma_z|\psi_2\rangle=0\;\;\text{if}\;\;\varepsilon_1\neq\varepsilon_2^\ast,
\end{equation}
and normalized by
\begin{equation}
\langle \psi|\sigma_z|\psi\rangle=\begin{cases}
\pm 1&\text{if}\;\;\varepsilon=\varepsilon^\ast\neq 0,\\
0&\text{if}\;\;\varepsilon\neq\varepsilon^\ast\;\;\text{or}\;\;\varepsilon=0.
\end{cases}\label{pseudonorm}
\end{equation}
The first line of Eq.\ \eqref{pseudonorm} applies to nondefective real eigenvalues. It excludes the exceptional points where two real eigenvalues of opposite pseudo-norm coalesce, with a single eigenvector of zero pseudo-norm. The $\pm 1$ sign of the pseudo-norm (the socalled Krein signature \cite{Che17}) distinguishes particle-hole conjugate states. Only states with pseudo-norm $+1$ can be excited from a zero-temperature condensate.

\subsection{Thermodynamic versus dynamic stability}

In a thermodynamically stable condensate all nonzero eigenvalues $\varepsilon$ of ${\cal H}_{\rm BdG}$ are real with pseudo-norm $\langle \psi|\sigma_z|\psi\rangle=\operatorname{sign}\varepsilon$. A singly-quantized vortex (winding number $\nu=1$) is generally a metastable state, it has an ``anomalous'' core mode with a $+1$ pseudo-norm but energy $\varepsilon<0$. Creating this quasiparticle from the condensate lowers the total energy, indicating a thermodynamic instability. The system remains dynamically stable, the anomalous mode does not grow in time if $\varepsilon$ is real: the vortex core precesses without spiraling out of the trap \cite{Fet01,Fet09,Fed01}.

A dynamical instability develops via a collision of real eigenvalues of opposite pseudo-norm (a Krein collision) \cite{Kap04,Mid10,Kol12,Kap13}. Since the BdG spectrum must remain symmetric under $\varepsilon\leftrightarrow\varepsilon^\ast$, eigenvalues cannot drift off the real axis into the complex plane individually. A dynamical instability arises if the anomalous mode at $-\varepsilon<0$ with pseudo-norm $+1$ merges with a phonon mode of pseudo-norm $-1$ and splits into a pair $-\omega_0\pm i\gamma$ of zero pseudo-norm. Because of particle-hole symmetry, there is also a collision at $+\varepsilon>0$ between an anomalous mode with pseudo-norm $-1$ and a phonon mode of pseudo-norm $+1$, splitting into $+\omega_0\pm i\gamma$. These four states form the quartet $\{\omega_0\pm i\gamma,-\omega_0\pm i\gamma\}$.

The two modes of the quartet with eigenvalue $\pm\omega_0+i\gamma$, $\gamma>0$, grow in time $\propto e^{\gamma t/\hbar}$, see the time dependence of the perturbation $\delta\Psi$ above Eq.\ \eqref{HBdGdef}. We will refer to $\gamma$ (or $\gamma/\hbar$) as the decay rate of the vortex. It is the rate of exponential growth of a small perturbation of the stationary vortex state, in the linear regime described by the BdG equation. The life time of the vortex is a different quantity, which also depends on the amplitude of the initial perturbation and on the nonlinear dynamics that follows.

In a harmonic trapping potential the singly-quantized vortex is dynamically stable because of an energy mismatch \cite{Lun97}: The anomalous mode for vortex-core precession in a trap of size $R$ is at $|\varepsilon_a|\simeq\hbar^2/mR^2$, while the first excited phonon mode is at the much higher energy $|\varepsilon_1|\simeq\hbar c/R$ (with sound velocity $c=\sqrt{gn_0/m}$). The ratio $|\varepsilon_1/\varepsilon_a|\simeq R/\xi_h\gg 1$. Krein collisions between the anomalous mode and a phonon mode are therefore suppressed in a harmonic trap \cite{Mid10}.

A different situation appears in a 2D trap with two length scales \cite{Gia20}: A negative-potential well of size $\sigma\gtrsim\xi_h$ inside a wide potential plateau of size $R$ raises the anomalous core-precession mode to $|\varepsilon_a|\simeq\hbar^2/m\sigma^2$, while the first phonon mode remains at $|\varepsilon_1|\simeq\hbar c/R\Rightarrow |\varepsilon_1/\varepsilon_a|\simeq\sigma^2/R\xi_h$. The anomalous mode is embedded in a dense spectrum of phonon modes if $R\gg\sigma^2/\xi_h$. Alternatively, the vortex can be placed at the center of a small disk enclosed by a ring-shaped tunnel barrier, which lifts the precession mode into the phonon spectrum and at the same time weakens its coupling to the phonons. (We will consider both geometries.) If the plateau has a chaotic shape, the phonon modes have Wigner-Dyson statistics and the dynamic stability of the vortex can be addressed using methods from random-matrix theory (RMT) \cite{handbook}.

The RMT model that we will formulate in the next section considers $N$ phonon modes of positive energy and positive pseudo-norm that are coupled to a vortex mode of positive energy and negative pseudo-norm. (By particle-hole symmetry this is equivalent to a negative energy, positive pseudo-norm mode coupled to $N$ negative energy, negative pseudo-norm modes.) We assume that the energy $\varepsilon_a$ of the vortex mode is large compared to the level spacing of the phonon modes, so the coupling between the modes near $+\varepsilon_a$ and $-\varepsilon_a$ can be disregarded. Particle-hole symmetry then does not play a role in the local spectral statistics near $\varepsilon_a$. As a matter of convenience, we shift the zero of energy so that the vortex mode is at zero energy in several of our RMT calculations, keeping in mind that the RMT model only applies to the positive-energy modes of the BdG Hamiltonian. 

\section{Random-matrix theory of Krein collisions}
\label{sec_RMT}

\subsection{Construction of the matrix ensemble}
\label{sec_RMT_construction}

For integer $N,\kappa$ define
\begin{equation}
H=\begin{pmatrix} H_+ & W\\ -W^\dagger & H_-\end{pmatrix},\;\;H=\eta H^\dagger \eta,\;\;\eta=\begin{pmatrix}
\openone_N&0\\
0&-\openone_\kappa
\end{pmatrix},
\label{eq:model}
\end{equation}
with $H_+=H_+^\dagger$ an $N\times N$ Hermitian matrix from the GUE ($\beta=2$) or GOE ($\beta=1$), $H_-=H_-^\dagger$ a given $\kappa\times\kappa$ Hermitian matrix, and $W$ an $N\times\kappa$ matrix of independent Gaussian couplings (real for $\beta=1$, complex for $\beta=2$) of zero mean and variance $\mathbb{E}[|W_{nm}|^2]=w^2$. The matrix $\eta$ is the indefinite metric of the pseudo-Hermitian $H$, with corresponding pseudo-norm $\langle\psi|\eta|\psi\rangle$.

This is a non-Hermitian variation of the ``doorway model'' in the RMT of chaotic scattering \cite{Sok97a,Sok97b,Koh10}, which describes the coupling of a small number of special states (doorway states, the eigenstates of $H_-$) to the dense spectrum of a chaotic system (eigenstates of $H_+$). For the doorway model one would replace $-W^\dagger$ by $+W^\dagger$, so that $H$ is Hermitian and the metric $\eta$ is replaced by the identity. 

The non-Hermitian model considered here has similar conditions for the applicability of a statistical treatment in the framework of RMT: The eigenstates of $H_-$ should lie in the bulk of the spectrum of $H_+$, far from the band edges. The band width $\Delta_+\simeq N\delta_+$ of $H_+$ (with $\delta_+$ the mean level spacing in the bulk) should thus be large compared to the band width $\Delta_-$ of $H_-$. There is no condition on the level spacing of $H_-$, it may consist of a single level.

We are interested in the case that the dimension $N$ of $H_+$ is much larger than the dimension $\kappa$ of $H_-$, focusing in particular on the case $\kappa=1$, $N\rightarrow\infty$. The pseudo-Hermitian operator $H$ then acts on a Pontryagin space (a space with an indefinite metric that has a finite number $\kappa$ of negative eigenvalues). The case that both $H_+$ and $H_-$ have the same large dimension is referred to as a Krein space. The RMT of Krein spaces has been developed in the context of ${\cal PT}$-symmetric systems \cite{Ahm03,Lue06,Mar16,Fei21,Fei22,Xia22,Kum25} --- open quantum systems with balanced gain and absorption. Here pseudo-Hermiticity has an altogether different origin, the bosonic commutation relation \cite{note1}. A random-matrix ensemble in a Pontryagin space with $\kappa=1$ was studied by Wojtylak \cite{Woj12}, in a different scaling limit: The coupling matrix elements in Ref.\ \onlinecite{Woj12} are scaled such that $w/\delta_+\propto\sqrt{N}$, and then the eigenvalue of nonpositive pseudo-norm converges for $N\rightarrow\infty$ to a deterministic limit. We keep $w/\delta_+$ fixed in the large-$N$ limit, in order to retain the statistical fluctuations that decide whether or not the anomalous mode is stable.

As a model for the Bose-Einstein condensate, the eigenvalues $E_j$ and eigenstates $|j\rangle$ of $H_+$ represent a set of $N$ phonon modes of the chaotic trap, with positive pseudo-norm, coupled to $\kappa$ vortex modes, with negative pseudonorm, by the vector $u_j=W^\dagger|j\rangle$ (still with independent Gaussian elements of variance $w^2$).

The case $\kappa=1$ of a singly-quantized vortex is of particular interest in that context. Then $H_-=E_a$ is the energy of the vortex-core precession mode before it is coupled to the chaotic sea of phonon modes (denoted $\varepsilon_a$ in the previous section). The Krein collision of the vortex mode with a phonon mode, of opposite pseudo-norm, signals the dynamical instability of the vortex. We keep $\kappa$ arbitrary where that does not complicate the calculation (in Sec.\ \ref{sec_Punstable}), because degenerate anomalous modes show a collective effect that is absent for $\kappa=1$. 

\subsection{Anomalous modes}

The number of anomalous modes satisfies a sum rule. Starting from the determinantal (Schur complement) identity
\begin{equation}
\det\begin{pmatrix}
A&B\\
C&D
\end{pmatrix}=\det( A)\det(D-CA^{-1}B),
\end{equation}
for an invertible square submatrix $A$, we have
\begin{subequations}
\label{PhiKrelation}
\begin{align}
&\det (\varepsilon-H)=\det(\varepsilon-H_+)\det\Phi(\varepsilon),\\
&\Phi(\varepsilon)=\varepsilon-H_-+W^\dagger(\varepsilon-H_+)^{-1}W\nonumber\\
&\qquad{}=\varepsilon-K(\varepsilon),\;\;K(\varepsilon)=H_- -\sum_{j=1}^N\frac{u_j^{\vphantom{\dagger}}u_j^\dagger}{\varepsilon-E_j},
\end{align}
\end{subequations}
for $\varepsilon$ not an eigenvalue of $H_+$. 

Take a real $\varepsilon$, not an eigenvalue of $H_+$. If there is a vector $\psi_a$, normalized to $\langle\psi_a|\psi_a\rangle=1$, such that $\Phi(\varepsilon)\psi_a=0$, then $\varepsilon$ is an eigenvalue of $H$ with eigenvector
\begin{equation}
\psi=\begin{pmatrix}
(\varepsilon-H_+)^{-1}W\psi_a\\
\psi_a
\end{pmatrix}.
\end{equation}
The pseudo-norm of $\psi$ is given by
\begin{equation}
\begin{split}
&\langle\psi|\eta|\psi\rangle=-\langle \psi_a|\Phi'(\varepsilon)|\psi_a\rangle=\langle\psi_a|{K}'(\varepsilon)|\psi_a\rangle-1,\\
&K'(\varepsilon)=\sum_{j=1}^N\frac{u_j^{\vphantom{\dagger}}u_j^\dagger}{(\varepsilon-E_j)^2}.
\end{split}
\label{eq:signature}
\end{equation}
(Here $\Phi'$ and $K'$ denote derivatives with respect to $\varepsilon$.)

The dynamically stable anomalous modes have $\Phi(\varepsilon)|\psi_a\rangle=0$ and $\langle \psi_a|\Phi'(\varepsilon)|\psi_a\rangle>0$ (negative pseudo-norm) for real $\varepsilon$. For $W=0$ the number of these anomalous modes is $n_a=\kappa$. Upon increasing $W$, Krein collisions with a positive pseudo-norm mode reduce $n_a$ by one and increase by one the number $n_{\rm pairs}$ of complex conjugate pairs of eigenvalues, so that we have the sum rule
\begin{equation}
n_a+n_{\rm pairs}=\kappa.
\end{equation}

\section{Probability that an anomalous mode is unstable}
\label{sec_Punstable}

The mean number $\mathbb{E}[n_a]$ of stable anomalous modes (with real positive energy and negative pseudo-norm) decays from $\kappa$ to zero upon increasing the coupling strength to the $N$ normal modes (of positive pseudo-norm). The difference $P_{\rm unstable}=1-\mathbb{E}[n_a]/\kappa$ is the probability that a given anomalous mode is unstable. (For $\kappa>1$ this expected fraction of unstable modes should be distinguished from the probability that at least one of the $\kappa$ modes is unstable.) Let us calculate that probability.

Our strategy is the following. We first write $\mathbb{E}[n_a]$ as the average of a counting formula of the Kac-Rice type. It contains the energy derivative of the matrix $K(\varepsilon)$ from Eq.\ \eqref{PhiKrelation}, because that derivative determines the sign of the pseudo-norm. We then identify the derivative with the delay time in a problem of chaotic scattering, for which the probability distribution is known.

\subsection{RMT formulation}

For any real $\varepsilon$ away from the poles $E_j$, the $\kappa\times\kappa$ Hermitian matrix $\Phi(\varepsilon)$ has $\kappa$ real eigenvalues $\mu_\alpha(\varepsilon)$, with eigenvectors $\psi_\alpha(\varepsilon)$ (normalized by $\langle\psi_\alpha|\psi_\alpha\rangle=1$). The matrix $K(\varepsilon)=\varepsilon-\Phi(\varepsilon)$ has the same eigenvectors as $\Phi$ and eigenvalues $k_\alpha(\varepsilon)=\varepsilon-\mu_\alpha(\varepsilon)$.

By virtue of the Hellmann-Feynman theorem, the derivative is
\begin{equation}
\begin{split}
&\mu'_\alpha(\varepsilon)=\langle\psi_\alpha(\varepsilon)|\Phi'(\varepsilon)|\psi_\alpha(\varepsilon)\rangle=1-s_\alpha(\varepsilon),\\
&s_\alpha(\varepsilon)=\langle\psi_\alpha(\varepsilon)|K'(\varepsilon)|\psi_\alpha(\varepsilon)\rangle\geq 0.
\end{split}
\end{equation}
Eq.\ \eqref{eq:signature} implies that each crossing of $\mu_\alpha(\varepsilon)$ through zero with a positive slope identifies one eigenvalue $\varepsilon$ of $H$ with negative pseudo-norm --- an anomalous mode. The total number of these anomalous modes is thus
\begin{equation}
n_a=\int d\varepsilon\,\sum_\alpha\delta\big(\mu_\alpha(\varepsilon)\big)[\mu_\alpha'(\varepsilon)]_+,
\label{eq:kacrice}
\end{equation}
with $[x]_+=x\;\theta(x)=\max(x,0)$ and $\theta(x)$ the unit step function. We assume generic simple zero crossings, excluding the exceptional parameter values at which a Krein collision occurs.

Eq.\ \eqref{eq:kacrice} is the Kac--Rice formula for the number of zeros of a random function \cite{Kac43,Ric45,Aza09,Fyo04}, in the variant that counts {\em upcrossings} only: The function $[\cdots]_+$ keeps the branches that cross zero with positive slope, because those identify the anomalous modes.

We seek the expectation value $\mathbb{E}[n_a]$ in the random-matrix ensemble, which we write in terms of the variables $k_\alpha$ and $s_\alpha$,
\begin{equation}
\mathbb{E}[n_a]=\int d\varepsilon \sum_{\alpha}\mathbb{E}\left[
\delta\bigl(\varepsilon-k_\alpha(\varepsilon)\bigr)
\bigl[1-s_\alpha(\varepsilon)\bigr]_+\right].\label{En-}
\end{equation}
In the large-$N$ regime where RMT applies, the integral over energies contains predominantly contributions from $\varepsilon$ in the bulk of the spectrum, where we may assume that the joint distribution of $K(\varepsilon)$ and $K'(\varepsilon)$ is independent of $\varepsilon$. This is the stationary bulk assumption, that the joint distribution of the $E_j$'s far from the band edges is unchanged if each $E_j$ is shifted by the same amount. 

Fix a reference energy $\varepsilon_0$ and denote $k_\alpha^0=k_\alpha(\varepsilon_0)$, $s_\alpha^0=s_\alpha(\varepsilon_0)$. Stationarity allows the delta function in Eq.\ \eqref{En-} to be integrated out,
\begin{align}
\mathbb{E}[n_a]={}&\int d\varepsilon \sum_{\alpha}\mathbb{E}\left[
\delta\bigl(\varepsilon-k_\alpha^0\bigr)
\bigl[1-s_\alpha^0\bigr]_+\right]\nonumber\\
={}&\sum_{\alpha}\mathbb{E}\bigl[[1-s_\alpha^0]_+\bigr],
\end{align}
which may equivalently be written as
\begin{equation}
\begin{split}
&\mathbb{E}[n_a]=\kappa-\sum_{\alpha=1}^\kappa
\mathbb{E}\bigl[\min(s_\alpha^0,1)\bigr],\\
&s_\alpha^0=\sum_{j=1}^N\frac{\langle\psi_\alpha|u_j^{\vphantom{\dagger}}u_j^\dagger|\psi_\alpha\rangle}{(\varepsilon_0-E_j)^2}.
\end{split}
\label{eq:mean-anomalous}
\end{equation}

\subsection{Mapping onto a chaotic scattering problem}

We can make analytical progress for the case that $H_{-}$ is proportional to the unit matrix, so covering both the case $\kappa=1$ relevant for the singly-quantized vortex, and the case of $\kappa>1$ anomalous modes that are degenerate for $W=0$ (at some energy $E_a$ in the bulk of the spectrum of $H_+$). For ease of notation we will not write the argument $\varepsilon_0$ in some equations.

For $H_-=E_a\openone_\kappa$ the states $\psi_\alpha$ that appear in Eq.\ \eqref{eq:mean-anomalous} are eigenstates of the $\kappa\times\kappa$ Hermitian matrix
\begin{align}
\tilde{K}(\varepsilon_0)={}&K(\varepsilon_0)-E_a\openone_\kappa=W^\dagger(H_+-\varepsilon_0)^{-1}W\nonumber\\
={}&\sum_{j=1}^N\frac{u_j^{\vphantom{\dagger}}u_j^\dagger}{E_j-\varepsilon_0}.
\end{align}
The unitary matrix (Cayley transform)
\begin{equation}
S=\frac{\openone_\kappa+i\gamma_c\tilde{K}}{\openone_\kappa-i\gamma_c\tilde{K}},\;\;\gamma_c=\frac{\delta_+}{\pi w^2},\label{eq:cayley}
\end{equation}
has a useful interpretation: It is the scattering matrix at energy $\varepsilon_0$ of a chaotic quantum dot with Hamiltonian $H_+$, coupled to the outside world via a $\kappa$-mode ballistic point contact (unit transmission probability for each of the $\kappa$ modes). The statistical distribution of $S$ for $N\rightarrow\infty$ at fixed $\kappa$ is the circular ensemble of RMT (CUE for $\beta=2$, COE for $\beta=1$). Since the Cayley transform maps circular ensemble onto Cauchy ensemble, it follows that the statistical distribution of $\tilde{K}$ is the Cauchy ensemble \cite{Bro95,Bee97}.

We need one more quantity. The derivative
\begin{align}
&{Q}(\varepsilon_0)=-i\hbar S^{-1/2}\frac{dS}{d\varepsilon_0}S^{-1/2}\nonumber\\
\quad{}&=2\hbar\gamma_c \bigl(\openone_\kappa+\gamma_c^2\tilde{K}^2\bigr)^{-1/2}\frac{d\tilde{K}}{d\varepsilon_0}\bigl(\openone_\kappa+\gamma_c^2\tilde{K}^2\bigr)^{-1/2}\label{QKprime}
\end{align}
is the symmetrized Wigner-Smith time delay matrix. For $S$ in the circular ensemble, $Q^{-1}$ is in the Laguerre ensemble \cite{Bro97} --- independently of $S$ (and hence independently of $\tilde{K}$). This detour via the RMT of chaotic scattering gives the statistical information we need to evaluate the average \eqref{eq:mean-anomalous}.

\subsection{Evaluation}

Eq.\ \eqref{eq:mean-anomalous} is the average of a nonlinear function of the variable
\begin{align}
&s_\alpha^0=\sum_{j=1}^N\frac{\langle\psi_\alpha|u_j^{\vphantom{\dagger}}u_j^\dagger|\psi_\alpha\rangle}{(\varepsilon_0-E_j)^2}=\langle\psi_\alpha|\tilde{K}'(\varepsilon_0)|\psi_\alpha\rangle\\
&{}=(2\hbar\gamma_c)^{-1}\langle\psi_\alpha|\bigl(\openone_\kappa+\gamma_c^2\tilde{K}^2\bigr)^{1/2}{Q}\bigl(\openone_\kappa+\gamma_c^2\tilde{K}^2\bigr)^{1/2}|\psi_\alpha\rangle,\nonumber
\end{align}
expressed in terms of the matrices $\tilde{K}$ and ${Q}$ via Eq.\ \eqref{QKprime}.

By construction, $\psi_\alpha$ is an eigenstate of $\tilde{K}$, the corresponding eigenvalue is $\lambda_\alpha$. We thus have
\begin{equation}
\begin{split}
&s_\alpha^0=(2\hbar\gamma_c)^{-1}(1+\gamma_c^2\lambda_\alpha^2)Q_{\alpha\alpha},\\
&Q_{\alpha\alpha}=\langle\psi_\alpha|{Q}|\psi_\alpha\rangle.
\end{split}
\end{equation}

We now use results from the RMT of chaotic scattering \cite{Bro95,Bee97,Bro97,Sav01}. The matrix $\tilde{K}$ has independently distributed eigenvalues and eigenvectors, which moreover are independent of the symmetrized time-delay matrix $Q$ \cite{Bro97}. (Without the symmetrization this would only be true for $\beta=2$.) We may thus consider separately the probability density of $\lambda_\alpha$ and of $Q_{\alpha\alpha}$. 

The eigenvalue density $\rho(\lambda)=\mathbb{E}[\sum_{\alpha=1}^\kappa\delta(\lambda-\lambda_\alpha)]$ has a Cauchy distribution \cite{Bro95},
\begin{equation}
\rho(\lambda)=\frac{\kappa\gamma_c/\pi}{1+\gamma_c^2\lambda^2}.
\end{equation}
This follows directly from the uniform distribution on the unit circle of the eigenvalues $e^{i\phi_\alpha}$ of $S$, and the relation
\begin{equation}
e^{i\phi_\alpha}=\frac{1+i\gamma_c\lambda_\alpha}{1-i\gamma_c\lambda_\alpha},
\end{equation}
see Eq.\ \eqref{eq:cayley}.

The quantity $Q_{\alpha\alpha}$ is the logarithmic derivative of an eigenvalue $e^{i\phi_\alpha}$ of $S$, the socalled partial delay time $\tau_\alpha$ \cite{Sav01}. To see this, use that $S$ and $\tilde{K}$ have the same eigenvectors $\psi_\alpha$, so $S|\psi_\alpha\rangle=e^{i\phi_\alpha}|\psi_\alpha\rangle$. One thus finds
\begin{align}
Q_{\alpha\alpha}={}&-i\hbar\langle\psi_\alpha|S^{-1/2}S'S^{-1/2}|\psi_\alpha\rangle\nonumber\\
={}&-i\hbar e^{-i\phi_\alpha}\langle\psi_\alpha|S'|\psi_\alpha\rangle\nonumber\\
={}&-i\hbar e^{-i\phi_\alpha}\frac{d}{d\varepsilon_0}\langle\psi_\alpha|S|\psi_\alpha\rangle\nonumber\\
={}&-i\hbar e^{-i\phi_\alpha}\frac{d}{d\varepsilon_0}e^{i\phi_\alpha}=\hbar\frac{d}{d\varepsilon_0}\phi_\alpha\equiv \tau_\alpha.
\end{align}
On the third line we have used that $\frac{d}{d\varepsilon_0}\langle\psi_\alpha|\psi_\alpha\rangle=0$. The marginal distribution of the partial delay times for $Q^{-1}$ in the Laguerre ensemble is known \cite{Sav01},
\begin{equation}
P(\tau)=\frac{(\beta/2)^{\beta\kappa/2}}{\kappa\tau_{\rm H}\Gamma(\beta\kappa/2)}(\tau/\tau_{\rm H})^{-2-\beta\kappa/2}e^{-\beta\tau_{\rm H}/2\tau},\;\;\tau>0,
\end{equation}
with $\tau_{\rm H}=2\pi\hbar/\delta_+$ the Heisenberg time (set by the mean level spacing $\delta_+$ of $H_+$). The first moment is $\mathbb{E}[\tau]=\tau_{\rm H}/\kappa\Rightarrow\mathbb{E}[\operatorname{Tr}Q]=\tau_{\rm H}$, as it should be (since $\operatorname{Tr}Q$ equals $2\pi\hbar$ times the density of states, which is just $1/\delta_+$).

\begin{widetext}
Collecting results, we obtain an integral expression for the mean number of anomalous modes,
\begin{align}
\mathbb{E}[n_a]={}&\kappa-\int_{-\infty}^\infty \rho(\lambda)d\lambda\int_0^\infty P(\tau)d\tau\,\min\bigl[(2\hbar\gamma_c)^{-1}(1+\gamma_c^2\lambda^2)\tau,1\bigr]\nonumber\\
={}&\frac{2}{\pi}\int_{0}^\infty dt\,\left[\frac{\kappa \Gamma \left(\tfrac{1}{2}\beta\kappa+1,\frac{1}{2}(t^2+1) \beta \xi^2\right)}{\Gamma \left(\tfrac{1}{2}\beta\kappa+1\right) (t^2+1)}-\frac{\xi^2 \Gamma \left(\tfrac{1}{2}\beta\kappa,\frac{1}{2}(t^2+1) \beta\xi^2\right)}{\Gamma \left(\tfrac{1}{2}\beta\kappa\right)}\right],\label{Enaresult}
\end{align}
with $\Gamma(a,x)=\int_x^\infty t^{a-1}e^{-t}dt$ the upper incomplete gamma function. The result depends on the dimensionless coupling strength
\begin{equation}
\xi=(2\hbar\gamma_c/\tau_{\rm H})^{-1/2}=\pi w/\delta_+.
\end{equation}
A single anomalous mode ($\kappa=1$) is unstable with probability 
\begin{equation}
P_{\rm unstable}=1-\mathbb{E}[n_a]_{\kappa=1}=\begin{cases}
1-\frac{2\xi}{\pi}\left[\frac{1}{\sqrt{2\pi}} e^{-\xi^2/4} K_0(\xi^2/4)
-\int_\xi^\infty dx\,\frac{ x^2-1}{ x \sqrt{x^2-\xi^2}}\operatorname{erfc}(x/\sqrt{2})\right]&\text{for}\;\;\beta=1,\\
\operatorname{erf}(\xi)&\text{for}\;\;\beta=2.
\end{cases}\label{Pkappais1}
\end{equation}
The function $K_0$ is the modified Bessel function of the second kind.
\end{widetext}

The integral \eqref{Enaresult} can be evaluated in closed form for integer $\beta\kappa/2$. In particular, for $\beta=2$ we find 
\begin{equation}
\begin{split}
&\mathbb{E}[n_a]_{\beta=2}=\kappa-\kappa\operatorname{erf}(\xi)+\frac{1}{\pi\xi}e^{-\xi^2}\sum_{m=1}^{\kappa-1}\frac{(\kappa-m)}{m!}I_m,\\
&I_m=\sum_{p=0}^{m-1}{{m-1}\choose p}\Gamma(p+1/2)\xi^{2(m-p)}.
\end{split}
\end{equation}

For $\xi\gg 1$ the average number of anomalous modes decays to zero as
\begin{equation}
\mathbb{E}[n_a]=e^{-\beta\xi^2/2}\xi^{\beta\kappa-3}\left[\frac{(2/\beta)^{(5-\beta\kappa)/2}}{\sqrt{\pi}\Gamma(\beta\kappa/2)}+{\cal O}(1/\xi)\right].
\end{equation}
For $\xi\ll 1$ the initial decay is
\begin{equation}
\kappa-\mathbb{E}[n_a]=\frac{4\xi}{\pi}\sqrt{\frac{2}{\beta}}\frac{\Gamma(\beta\kappa/2+1/2)}{\Gamma(\beta\kappa/2)}+{\cal O}(\xi^2),\label{initialdecay}
\end{equation}
which for $\kappa\gg 1$ grows as $\sqrt{\kappa}$. The probability that a given anomalous mode is unstable thus \textit{decreases} $\propto 1/\sqrt{\kappa}$ for large $\kappa$. 

This enhanced stability is a collective effect of degenerate anomalous modes. It requires that their energy spacing $\delta_-$ is small compared to $w$. In the opposite regime $\delta_-\gg w$ of well-separated levels we expect that, at weak coupling, the $\kappa$ anomalous modes become unstable independently, each with the $\kappa=1$ instability probability.

\begin{figure}[tb]
\centerline{\includegraphics[width=0.9\linewidth]{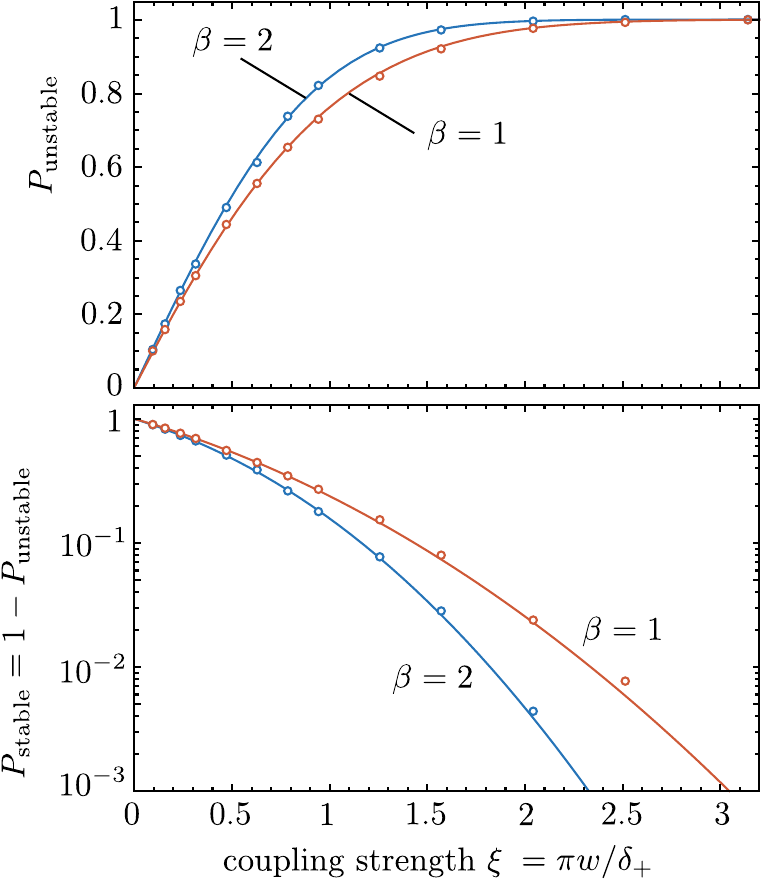}}
\caption{
Top panel: Probability $P_{\text{unstable}}$ that a single anomalous mode ($\kappa=1$) becomes unstable as a result of a Krein collision with a normal mode. The data points are calculated numerically from the random Hamiltonian \eqref{eq:model}, averaged over $10^4$ matrices $H_+$ of size $100\times 100$ in the GOE ($\beta=1$) or GUE ($\beta=2$). (Mean level spacing $\delta_+$ at the center of the band, aligned with the energy $E_a$ of the anomalous mode.) The coupling matrix $W$ between normal and anomalous modes has real ($\beta=1$) or complex ($\beta=2$) matrix elements, independently Gaussian distributed with zero mean and variance $w^2$. The curves are the analytical results \eqref{Pkappais1} in the $N\rightarrow\infty$ limit. The lower panel shows the probability $P_{\rm stable}=1-P_{\text{unstable}}$ that the mode remains stable, on a logarithmic scale, to illustrate the $e^{-\beta\xi^2/2}$ asymptote.
}
\label{fig_stable}
\end{figure}

In Fig.\ \ref{fig_stable} we check the analytical formula \eqref{Pkappais1} by sampling random matrices in the GOE or GUE. 

\section{Decay rate of an unstable anomalous mode}
\label{sec_decay}

We now consider a single anomalous mode ($\kappa=1$), which has become dynamically unstable as a result of a Krein collision with a normal mode, producing a pair of states with zero pseudo-norm at complex eigenvalues $\omega_0\pm i\gamma$. We compute the statistical distribution of the decay rate $\gamma$, in the RMT ensemble of Sec.\ \ref{sec_RMT_construction}. The model has two independent energy scales, the root-mean-square coupling matrix element $w$ and the mean level spacing $\delta_+$ of the normal modes. From these we form the dimensionless coupling strength $\xi=\pi w/\delta_+$ and the golden-rule width $\Gamma_\ast=\pi w^2/\delta_+=w\xi$ of the anomalous mode. The relevant parameter is the ratio $\Gamma_\ast/\delta_+=\xi^2/\pi$ of this energy width and the energy spacing of the normal modes.

\subsection{Weak coupling}
\label{sec:gammaweak}

For $\xi\ll1$ the anomalous mode (at energy $E_a$) is effectively coupled only to a single normal mode (the nearest one, at energy $E_j$), via the $2\times 2$ effective Hamiltonian
\begin{equation}
H_{\text{eff}}=\begin{pmatrix}
E_j&W_{ja}\\
-W_{ja}^\ast&E_a
\end{pmatrix}.
\end{equation}
The anomalous mode is unstable for $2|W_{ja}|>|E_a-E_j|\equiv\delta E$, with decay rate
\begin{equation}
\gamma=\sqrt{|W_{ja}|^2-\delta E^2/4}.
\end{equation}

The Gaussian distribution of $W_{ja}$, with zero mean and variance $\mathbb{E}[|W_{ja}|^2]=w^2$, gives for the norm $\rho=|W_{ja}|^2$ the $\beta$-dependent Porter-Thomas distribution \cite{Mehta},
\begin{equation}
P_{\rm PT}(\rho)=\begin{cases}(2\pi\rho w^2)^{-1/2}
\exp \left(-\tfrac{1}{2}\rho/w^2\right)&\text{for}\;\;\beta=1,\\
w^{-2}\exp \left(-\rho/w^2\right)&\text{for}\;\;\beta=2.
\end{cases}\label{PPTdef}
\end{equation}

For $\delta E\ll \delta_+$ the probability density function $P(\delta E)=2/\delta_+$ (a direct consequence of translational invariance of the energy spectrum) \cite{note2}. As a check, the resulting probability that the mode is unstable, to leading order in $\xi$,
\begin{align}
P_{\rm unstable}={}&\int_0^\infty d\rho\, P_{\rm PT}(\rho)\frac{4\sqrt{\rho}}{\delta_+}\nonumber\\
={}&\begin{cases}
4\sqrt{2}\pi^{-3/2}\xi&\text{for}\;\;\beta=1,\\
2\pi^{-1/2}\xi&\text{for}\;\;\beta=2,
\end{cases}
\end{align}
reproduces Eq.\ \eqref{initialdecay} for $\kappa=1$.

To the same leading order in $\xi$, the decay rate for a given $\rho$ has the probability density function
\begin{align}
P(\gamma|\rho)={}&(1-4\sqrt{\rho}/\delta_+)\delta(\gamma)\nonumber\\
&+\frac{2}{\delta_+}\int_0^{2\sqrt{\rho}}\delta\biggl(\gamma-\sqrt{\rho-\delta E^2/4}\biggr)\,d\delta E\\
={}&(1-4\sqrt{\rho}/\delta_+)\delta(\gamma)+\frac{4\gamma}{\delta_+\sqrt{\rho-\gamma^2}}\theta(\rho-\gamma^2).\nonumber
\end{align}
The delta function sets $\gamma=0$ for a stable mode. One further integration over $\rho$ gives
\begin{align}
P(\gamma)={}&\int_{0}^\infty P(\gamma|\rho)P_{\rm PT}(\rho)d\rho\nonumber\\
={}&(1-P_{\rm unstable})\delta(\gamma)+P_{\rm unstable}\Pi(\gamma),\\
\Pi(\gamma)={}&\begin{cases}
(\gamma/2w^2)e^{-\gamma^2/4w^2}K_0(\gamma^2/4w^2)&\text{for}\;\;\beta=1,\\
(2\gamma/w^2)e^{-\gamma^2/w^2}&\text{for}\;\;\beta=2,
\end{cases}\label{Pigammaweak}
\end{align}
The function $\Pi(\gamma)$ is the conditional probability density function of the decay rate, given that the mode is unstable. 

The mean decay rate $\bar{\gamma}$ of an unstable mode, the first moment of $\Pi(\gamma)$, is of order $w$, much larger than golden-rule width $\Gamma_\ast=w\xi$ in the weak-coupling regime $\xi\ll 1$.

\subsection{Strong coupling}
\label{sec:gammastrongsec}

For the opposite strong-coupling regime $\xi\gg 1$ we go back to Eq.\ \eqref{PhiKrelation}, which for $\kappa=1$ identifies the eigenvalue $\varepsilon$ of the anomalous mode as a root of the scalar function $\Phi(\varepsilon)$,
\begin{equation}
\Phi(\varepsilon)=\varepsilon-E_a+\sum_{j=1}^N\frac{|u_j|^2}{\varepsilon-E_j}=0.\label{Phikappa1}
\end{equation}
Setting $\varepsilon=\omega_0+i\gamma$ and taking the imaginary part gives
\begin{equation}
\sum_{j=1}^N\frac{|u_j|^2}{(\omega_0-E_j)^2+\gamma^2}=1.\label{seculareq}
\end{equation}

When $\xi\gg 1$ the anomalous mode is effectively coupled to a large number of normal modes, so the sum over modes in Eq.\ \eqref{seculareq} self-averages to
\begin{align}
&\int_{-\infty}^\infty \frac{dE}{\delta_+}\frac{w^2}{(\omega_0-E)^2+\bar{\gamma}^2}=\frac{\pi w^2}{\bar{\gamma}\delta_+}=1\nonumber\\
&\Rightarrow\bar{\gamma}=\pi w^2/\delta_+=\Gamma_\ast.\label{bargammastrong}
\end{align}

Because of spectral rigidity of the $E_j$'s, fluctuations of $\gamma$ around the mean $\bar{\gamma}$ are predominantly due to fluctuations  of the $u_j$'s. To compute the variance of $\gamma$ we substitute $\gamma = \bar{\gamma} + \delta\gamma$ and $|u_j|^2 = w^2 + \delta \rho_j$ into Eq.\ \eqref{seculareq}, expand to first order in the fluctuations, and replace the variance of the sum of independently fluctuating $\delta\rho_j$'s by the sum of the variances,
\begin{align}
&\delta\gamma/\bar{\gamma}= \sum_j \frac{\delta \rho_j}{(\omega_0-E_j)^2+\bar{\gamma}^2}\nonumber\\
&\Rightarrow\operatorname{Var}[\delta\gamma/\bar{\gamma}]\approx\int_{-\infty}^\infty\frac{dE}{\delta_+}\,\frac{\operatorname{Var}[\delta\rho]}{[(\omega_0-E)^2+\bar{\gamma}^2]^2}\nonumber\\
&\qquad\qquad\qquad{}=\operatorname{Var}[\delta\rho]\frac{\pi}{2\delta_+\bar{\gamma}^3}.
\end{align}
The variance of $\delta\rho$ follows from the Porter-Thomas distribution \eqref{PPTdef},
\begin{equation}
\operatorname{Var}[\delta\rho]=\int_0^\infty \rho^2 P_{\rm PT}(\rho)\,d\rho-w^4=2w^4/\beta,
\end{equation}
which produces the simple answer
\begin{equation}
\operatorname{Var}[\gamma]=w^2/\beta.\label{vargammastrong}
\end{equation}

We conclude that the probability density function of $\gamma$ in the strong-coupling regime $\xi\gg 1$ is narrowly peaked at the golden-rule width $\bar{\gamma}=\Gamma_\ast$, with standard deviation smaller than the mean by a factor $\xi\sqrt{\beta}$.

\subsection{Full crossover}
\label{sec:crossover}

The full crossover from weak to strong coupling can be computed in closed form for $\beta=2$.

Let $z=\omega_0+i\gamma$, $\gamma>0$, be a complex eigenvalue of $H$ and $\psi={u\choose v}$ the corresponding right eigenvector, with $u$ a complex vector of length $N$ and $v$ a complex scalar. As in Eq.\ \eqref{pseudonorm}, the eigenvector of a complex eigenvalue has zero pseudo-norm, now with respect to the metric $\eta$ of Eq.\ \eqref{eq:model},
\begin{equation}
\langle\psi|\eta|\psi\rangle=0\Rightarrow \langle u|u\rangle=|v|^2\neq 0.
\end{equation}
We may thus normalize $\psi$ such that $v=1$ and $u$ is a \textit{unit vector}. This observation is the key to the calculation.

We shift the zero of energy so that $E_a=0\Rightarrow H_-=0$, and the Hamiltonian \eqref{eq:model} has the form
\begin{equation}
H=\begin{pmatrix} H_+ & W\\ -W^\dagger & 0\end{pmatrix}.
\end{equation}
From $H|\psi\rangle=z|\psi\rangle$ with $\psi={u\choose 1}$ we have
\begin{equation}
-W^\dagger |u\rangle=z,\;\;\langle u|u\rangle=1.
\end{equation}

If the unit vector $u$ and the Gaussian vector $W$ would be independent, this equation would tell us that $z$ has the Gaussian distribution $\propto e^{-|z|^2/w^2}$. As derived in App.\ \ref{app_crossover}, the correlations between $u$ and $W$ modify this distribution in two ways: The Gaussian is displaced along the imaginary axis, so that it is centered at $z=i\Gamma_\ast$ (with $\Gamma_\ast=w\xi$ the golden-rule width), and a mirror image centered at $z=-i\Gamma_\ast$ is subtracted. The difference vanishes linearly on the real axis, which expresses the repulsion of the complex conjugate pair $z,z^\ast$. The resulting distribution is
\begin{equation}
P(z)\propto\left(e^{-|z-i\Gamma_\ast|^2/w^2}-e^{-|z+i\Gamma_\ast|^2/w^2}\right),\;\;\operatorname{Im}z>0.\label{Pzcrossover}
\end{equation}

Upon integrating out $\operatorname{Re}z$ and normalizing we arrive at the $\beta=2$ probability density function of the decay rate $\gamma$ of an unstable anomalous mode,
\begin{equation}
\begin{split}
&\Pi(\gamma)=\frac{1}{C}\left(e^{-(\gamma-\Gamma_\ast)^2/w^2}-e^{-(\gamma+\Gamma_\ast)^2/w^2}\right),\;\;\gamma>0,\\
&C=\sqrt{\pi}w\operatorname{erf}(\xi)=\sqrt{\pi}wP_{\text{unstable}}.
\end{split}\label{Pgammacrossover}
\end{equation}
The unconditional distribution (including stable anomalous modes with $\gamma=0$) is
\begin{equation}
P(\gamma)=\operatorname{erfc}(\xi)\delta(\gamma)+\operatorname{erf}(\xi)\Pi(\gamma).
\end{equation}

\begin{figure}[tb]
\centerline{\includegraphics[width=0.9\linewidth]{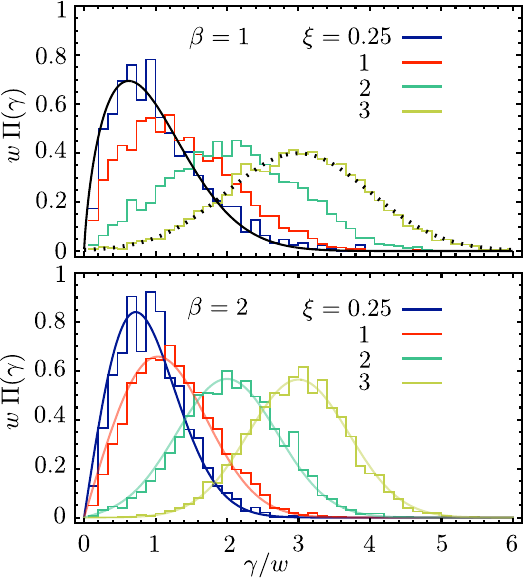}}
\caption{Probability density function $\Pi(\gamma)$ of the decay rate $\gamma$ of an unstable anomalous mode, for different values of the coupling strength $\xi=\pi w/\delta_+$. (The vertical axis is in units of $1/w$, so that the area under each curve equals unity.) The histograms are calculated numerically from the random Hamiltonian \eqref{eq:model}, averaged over $4000$ matrices $H_+$ of size $150\times 150$ in the GOE ($\beta=1$) or GUE ($\beta=2$). The solid curves for $\beta=2$ are the $N\rightarrow\infty$ result \eqref{Pgammacrossover}. For $\beta=1$ we show the small-$\xi$ asymptotics \eqref{Pigammaweak} (solid) and the Gaussian large-$\xi$ asymptotics (dashed, mean $\Gamma_\ast$, variance $w^2$).
}
\label{fig_gammamaintext}
\end{figure}

The function $\Pi(\gamma)$, plotted in Fig.\ \ref{fig_gammamaintext}, describes the crossover from the $\beta=2$ Rayleigh distribution \eqref{Pigammaweak} at weak coupling ($\xi\ll 1$) to a Gaussian with mean and variance \eqref{bargammastrong}, \eqref{vargammastrong} at strong coupling $(\xi\gg 1$). Its first moment, the mean decay rate $\bar{\gamma}$ of an unstable mode, equals
\begin{equation}
\bar{\gamma}=\frac{\Gamma_\ast}{\operatorname{erf}(\xi)}.
\end{equation}
The unconditional expectation value $\mathbb{E}[\gamma]$, including both stable and unstable anomalous modes, is the golden rule width,
\begin{equation}
\mathbb{E}[\gamma]=P_{\text{unstable}}\bar{\gamma}=\Gamma_*.\label{Egamma}
\end{equation}
This equality is not specific for $\beta=2$. It follows from a sum rule, derived in App.\ \ref{app_Egamma}, which holds exactly for each individual realization of the matrix $H_+$ and of the coupling vector $W$ (for any $N$, without any assumption on their statistics): If the bare energy $E_a$ of the anomalous mode is swept through the spectrum of the normal modes, the decay rate $\gamma(E_a)$ --- equal to zero in the intervals where the mode is stable --- integrates to
\begin{equation}
\int_{-\infty}^\infty \gamma(E_a)\,dE_a=\pi W^\dagger W=\pi\sum_{j=1}^N|u_j|^2.\label{sumrule_main}
\end{equation}
In the large-$N$ limit, for $E_a$ in the bulk of the spectrum, the sum rule \eqref{sumrule_main} implies that $\mathbb{E}[\gamma]=\Gamma_\ast$ for $\beta=1$ as well as for $\beta=2$, at any coupling strength.

We focused here on the decay rate, the imaginary part of the complex eigenvalue, but Eq.\ \eqref{Pzcrossover} also contains information on the real part. The displacement $\delta\omega=\operatorname{Re}z-E_a$ of the unstable mode from the energy $E_a$ of the uncoupled anomalous mode is statistically independent of the decay rate $\gamma$ and has, for $\beta=2$, a Gaussian distribution of zero mean and variance $w^2/2$.

\section{Test of RMT on a superfluid vortex model}
\label{sec_test}

We test the random-matrix model \eqref{eq:model} on a physics model of a superfluid vortex in an irregularly shaped trap. Our aim is to show that RMT captures the essential physics using results that follow directly from the discretized Gross-Pitaevskii (GP) and Bogoliubov-de Gennes (BdG) equations.

\subsection{Geometry}
\label{sec_geometry}

We consider a 2D condensate in a potential $V(\bm r)$ that satisfies three design criteria: (i) the vortex's core precession mode must lie within the phonon spectrum of the surrounding condensate, (ii) the irregular boundary must break angular momentum conservation, and (iii) the coupling between the core mode and the phonon bath must be tunable.

We address the first criterion by introducing a central attractive Gaussian well of depth $D$ and width $\sigma$, two parameters that control the energy of the core mode relative to the phonon spectrum.
For the second criterion we introduce a boundary potential $V_{\rm wall}(\bm r)$ that confines the condensate to a region of irregular shape, whose enclosed area $\pi R^2$ controls the mean level spacing of the phonon spectrum.
The third criterion is addressed by the introduction of a ring-shaped barrier that separates the vortex from the phonon bath: its height $V_b$ controls the coupling strength, while its radius $a$ and half-width $b$ are fixed.

The resulting potential is
\begin{equation}
V(\bm r)=-D e^{-r^2/(2\sigma^2)}+V_b B((r-a)/b)+V_{\rm wall}(\bm r),
\label{Vtrap}
\end{equation}
where $B$ is the barrier profile,
\begin{equation}
B(x)=\begin{cases}
\exp\!\left(1-\dfrac{1}{1-x^2}\right),& |x|<1,\\
0,& |x|\geq1.
\end{cases}
\end{equation}
The plateau has density $n_0$, chemical potential $\mu=gn_0$, sound velocity $c=\sqrt{\mu/m}$, and healing length $\xi_h=\hbar/\sqrt{2m\mu}$.
We express all model lengths in units of $\ell=\hbar/\sqrt{m\mu}=\sqrt{2}\xi_h$.

Both the well and the barrier are rotationally symmetric, so the chaotic scattering of the phonons is due to the irregular shape of the plateau. The wall is a smooth step of height $V_w=4\mu$ and width $d=0.5\,\ell$,
\begin{equation}
V_{\rm wall}(\bm r)=\frac{V_w}{1+e^{-[r-\rho_b(\theta)]/d}},\label{Vwall}
\end{equation}
whose half-height contour in polar coordinates is
\begin{equation}
\rho_b(\theta)=R\frac{1+\sum_n(a_n\cos n\theta+b_n\sin n\theta)}
{\sqrt{1+\tfrac12\sum_n(a_n^2+b_n^2)}}.\label{rhob}
\end{equation}
The sums run over $n=2,4,6,8$. The coefficients $a_n,b_n$ are Gaussian variables of zero mean.
We only consider even $n$ to enforce a $\pi$-rotation symmetry of the potential.
The normalization ensures that the enclosed area is $\pi R^2$.
For each realization we sample this area uniformly within $15\%$ of its nominal value $\pi R_0^2$, with $R_0$ listed in Table~\ref{table_RMT}.

While geometry \eqref{Vtrap} is unusual, it combines features of cold atom traps that are well established. Flat-bottomed ``box'' traps for quasi-2D and 3D condensates are studied in Refs.\ \onlinecite{Gau13,Cho15,Nav21}. Optical potentials of essentially arbitrary shape can be projected with a digital micromirror device \cite{Gau16} or painted with acousto-optic deflectors, the latter with diameters up to the millimeter scale \cite{Fry26}. Ring-shaped potentials and tunnel barriers of adjustable height are well-known elements of atomtronic circuits \cite{Ami21}. Chaotic billiards for cold atoms, including the Bunimovich stadium, have been realized with optical potentials \cite{Mil01,Fri01}, and it has been demonstrated that the Bogoliubov spectrum of such a condensate has the Wigner-Dyson statistics from RMT \cite{Zha04}.

\begin{figure}[tb]
\centering
\includegraphics[width=\linewidth]{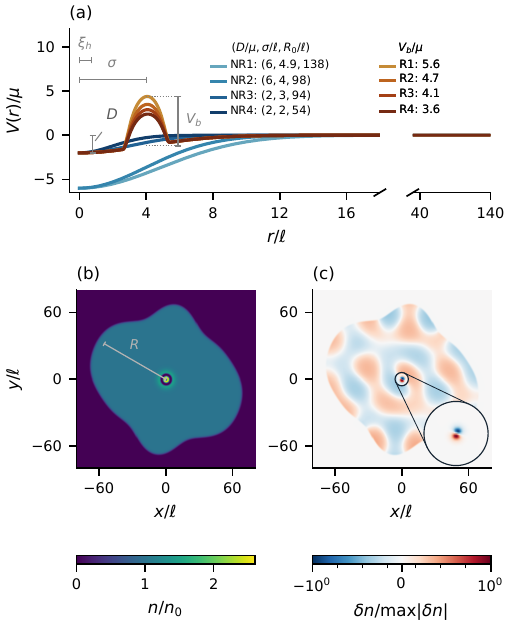}
\caption{Confining geometry and a vortex mode solution.
(a) Radial central-potential profiles for the eight configurations.  The irregular confining wall is omitted from these profiles because its position varies between realizations.
(b) Stationary Gross--Pitaevskii density $n/n_0$ for a realization of the R1 ensemble.
(c) Density perturbation of the unstable BdG vortex mode, normalized by its maximum absolute amplitude.
The color scale is logarithmic for $|\delta n|/\max|\delta n|>10^{-3}$ and linear around zero.
The circular enlargement shows the core within $r\le6\ell$ on a linear color scale.}
\label{fig_geometry}
\end{figure}

In our simulations we use eight ensembles of configurations of the potential \eqref{Vtrap}, four with a barrier (R1, R2, R3, R4) and four without (NR1, NR2, NR3, NR4).
Fig.\ \ref{fig_geometry}(a) shows the radial profiles of the central well and barrier for these eight ensembles, with the parameters listed in Table \ref{table_RMT}. 
For every realization of the irregular wall, we solve the stationary GP equation self-consistently to obtain the condensate wave function.
Fig.\ \ref{fig_geometry}(b) shows the stationary GP density for a realization of the R1 ensemble.
We construct the BdG Hamiltonian for each solution and solve the eigenvalue problem to obtain the phonon spectrum and the core mode.
Fig.\ \ref{fig_geometry}(c) shows the first order density perturbation $\delta n(\bm r,0)$ of an unstable BdG vortex mode, whose amplitude is:
\begin{equation*}
\delta n(\bm r,t)=2\operatorname{Re}\bigl[(\Psi^\ast u+\Psi v)e^{-i\varepsilon t/\hbar}\bigr].
\end{equation*}
The dipolar density perturbation near the origin (see the enlarged view) corresponds to a displacement of the vortex core, while the extended perturbation in Fig.\ \ref{fig_geometry}(c) shows its hybridization with the phonons in the chaotic trap.

\subsection{Extraction of the RMT parameters}
\label{sec_parameters}

The predicted instability probability $P_{\rm unstable}$ and decay rate distribution $\Pi(\gamma)$ depend only on the mean phonon level spacing $\delta_+$ and the root-mean-square coupling $w$ of the phonons to the vortex core.
To extract these parameters, we discretize the BdG Hamiltonian of Eq.~\eqref{HBdGdef} on a square grid and construct an effective Hamiltonian that couples the positive-energy core mode to phonon modes of opposite pseudo-norm.
Because the vortex mode of the BdG Hamiltonian in a chaotic trap is a hybrid of core motion and sound, we first construct the bare core mode and the phonon modes separately, and then compute their coupling.
We explain the procedure in detail in App.~\ref{app_reduction}, and summarize it here.

We first identify the bare core modes by considering the energy Hessian $M = \sigma_z{\cal H}_{\rm BdG}$, a Hermitian operator with exactly two negative eigenvalues: the two directions that displace the core towards lower energies.
We define the core modes by identifying a basis of the two-dimensional negative subspace of $M$ that diagonalizes the metric $\sigma_z$, as described in App.~\ref{app_reduction}.
These two core modes are related by particle-hole conjugation and normalized to opposite pseudo-norms: one is the negative-norm core mode $|\psi_{\rm c}\rangle$ with energy $E_a^{\rm bare}=-\langle\psi_{\rm c}|M|\psi_{\rm c}\rangle>0$, and the other is its positive-norm conjugate $|\bar\psi_{\rm c}\rangle$ with energy $-E_a^{\rm bare}$.

Then we identify the bare phonon modes $|\psi_j\rangle$ as the eigenvectors of ${\cal H}_{\rm BdG}$ projected to the subspace that is $\sigma_z$-orthogonal to both $|\psi_{\rm c}\rangle$ and $|\bar\psi_{\rm c}\rangle$.
We retain $N$ positive-energy phonons in a spectral interval around the bare core energy, together with their particle-hole conjugates.
Phonons outside the retained spectrum contribute a frequency-dependent self-energy to the core modes, which we account for by correcting the bare core and phonon modes.

Finally, we restrict all phonon and core modes to those whose energy has a positive real part, and compute the effective Hamiltonian $H_{\rm eff}$ that couples the core mode to the phonons.
The result is the $(N+1)\times(N+1)$ pseudo-Hermitian matrix:
\begin{equation}
H_{\rm eff}=\begin{pmatrix}{\rm diag}(E_1,\ldots,E_N)&\bm{u}\\ -\bm{u}^\dagger&\varepsilon_a\end{pmatrix}.\label{Heff}
\end{equation}
The core energy $\varepsilon_a$, the phonon levels $E_j$, and the couplings $u_j$ include the virtual shifts from the eliminated modes.
This is the RMT Hamiltonian \eqref{eq:model} for $\kappa=1$, in the basis of eigenstates $|j\rangle$ of $H_+$, with $H_-=\varepsilon_a$ (the energy $E_a$ of the uncoupled anomalous mode in Secs.\ \ref{sec_Punstable} and \ref{sec_decay}) and with coupling vector $W=\bm{u}$. (The elements $u_j=\langle j|W\rangle$ are the complex conjugates of those defined in Sec.\ \ref{sec_RMT_construction}, which is of no consequence because only $|u_j|^2$ enters for $\kappa=1$.)
Diagonalizing $H_{\rm eff}$ gives rise to hybridized modes with complex eigenvalues $\omega_0\pm i\gamma$ when the core mode is unstable.
We ensure that the eigenvalues of $H_{\rm eff}$ give the same stable/unstable classification as the full BdG spectrum in every realization.
We validate the reduction by comparing the eigenvalues of $H_{\rm eff}$ with those obtained by direct diagonalization of the full BdG Hamiltonian, finding agreement on the stability of the vortex in all realizations for a sufficiently large number of phonon modes $N$.

The RMT parameters are local quantities, evaluated at the real part $E_v$ of the hybridized vortex-mode energy.
For each realization we take the $N_w$ phonon levels inside an energy window $(E_v-h,E_v+h)$ and set
\begin{equation}
\begin{split}
&\delta_+=\frac{2h}{N_w},\quad w^2=\frac{1}{N_w}\sum_{j\in{\rm window}}|u_j|^2,\\
&\Gamma_\ast=\pi w^2/\delta_+,\quad \xi=\pi w/\delta_+.
\end{split}\label{calibration}
\end{equation}
Because the phonon spectrum in 2D is not uniform, we calibrate the energy window width $h$ to ensure an accurate estimate of the local mean level spacing $\delta_+$, as described in App.\ \ref{app_calibration}.

\begin{table}
\setlength{\tabcolsep}{2.5pt}
\begin{tabular}{lcccccccc}
\hline\hline
 & $D/\mu$ & $\sigma/\ell$ & $V_b/\mu$ & $R_0/\ell$ & $\varepsilon_a/\mu$ & $10^3\,\Gamma_\ast/\mu$ & $Q$ & $\varepsilon_a/\delta_+$\\
\hline
R1 & 2 & 4 & 5.6 & 60 & 0.182 & 0.164 & 1110 & 33\\
R2 & 2 & 4 & 4.7 & 60 & 0.170 & 0.571 & 299 & 29\\
R3 & 2 & 4 & 4.1 & 60 & 0.159 & 1.23 & 130 & 25\\
R4 & 2 & 4 & 3.6 & 60 & 0.147 & 2.13 & 69 & 22\\
NR1 & 6 & 4.9 & 0 & 138 & 0.062 & 1.51 & 42 & 21\\
NR2 & 6 & 4 & 0 & 98 & 0.088 & 2.86 & 31 & 22\\
NR3 & 2 & 3 & 0 & 94 & 0.091 & 4.39 & 21 & 22\\
NR4 & 2 & 2 & 0 & 54 & 0.165 & 12.4 & 13 & 25\\
\hline\hline
\end{tabular}
\caption{Parameters that connect the RMT Hamiltonian \eqref{eq:model} to the BdG Hamiltonian of the superfluid vortex in the trap \eqref{Vtrap}. The ring configurations R1--R4 have a barrier of radius $a=4\,\ell$ and half-width $b=1.5\,\ell$; the no-ring configurations NR1--NR4 have no barrier. The core-mode energy $\varepsilon_a$ is the diagonal matrix element of the effective Hamiltonian \eqref{Heff} for the core mode. The golden-rule width $\Gamma_\ast=\pi w^2/\delta_+$ follows from the root-mean-square coupling $w$ and the mean level spacing $\delta_+$ counted in the local calibration window of each cavity (App.\ \ref{app_calibration}), and $Q=\varepsilon_a/\Gamma_\ast$. $R_0$ is the nominal radius. The last four columns give ensemble means.}
\label{table_RMT}
\end{table}

\subsection{Symmetry class}
\label{sec_symmetry}

The coupling vector $\bm{u}$ is complex. The real and imaginary parts of $u_j$ are the two components of the gradient of a chaotic wave function, which are independent Gaussians of equal variance. So $|u_j|^2$ has the $\beta=2$ Porter-Thomas distribution \eqref{PPTdef}.

The phonon Hamiltonian $H_+$ is near the crossover between the GOE ($\beta=1$) and GUE ($\beta=2$) symmetry classes. Without the vortex it would be GOE, but the superflow of the vortex breaks time-reversal symmetry. A phonon of energy $\varepsilon_a$ and wave length $\gg\xi_h$ that encircles a singly-quantized vortex acquires an acoustic Aharonov-Bohm phase $2\pi\alpha$, with $\alpha=\varepsilon_a/\mu$ \cite{Cou15}. The GOE--GUE crossover happens when $\alpha$ becomes comparable to $\sqrt{\delta_+/E_{\rm T}}$, with $E_{\rm T}\simeq\hbar c/R$ the Thouless energy \cite{Bee97}. Since $E_{\rm T}/\delta_+\simeq\varepsilon_a R/\hbar c$, the crossover parameter is $p_c=(\varepsilon_a/\mu)^{3/2}(R/\ell)^{1/2}$. We have simulated a scalar wave model of the plateau with a flux line at the vortex, and found the crossover at a value $p_c\approx 0.3$. 

The ensembles studied in what follows have $p_c$ in the range $0.3$--$0.5$, at or just above the crossover. We will compare with the RMT results for $\beta=2$, that is, for a GUE phonon spectrum. We checked that a mixed ensemble, with a GOE phonon spectrum and $\beta=2$ Porter-Thomas couplings, gives very close results.

\begin{figure}[tb]
\centering
\includegraphics[width=\linewidth]{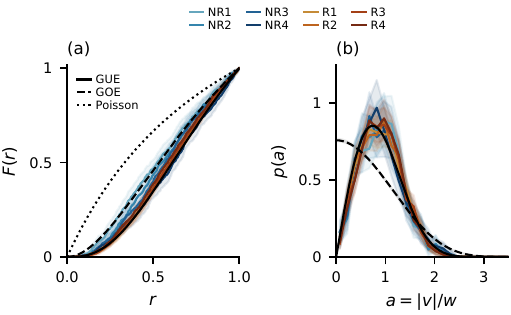}
\caption{Local bath-level and core--bath coupling statistics within the primary calibration windows.
(a) Cumulative fraction $F(r)$ of adjacent-gap ratios at or below $r$, with $r=\min(s_j,s_{j+1})/\max(s_j,s_{j+1})$ and $s_j=E_{j+1}-E_j$; all three levels lie inside the window.
(b) Probability density $p(a)$ of the normalized coupling magnitude $a=|v|/w$, where $w$ is the root-mean-square coupling in the same cavity window. 
The curves show configuration averages over the eight ensembles with their respective 95\% bootstrap confidence intervals.
Black solid, dashed, and dotted curves show GUE, GOE, and Poisson references respectively.
These distributions provide local diagnostics of the random-matrix comparison.}
\label{fig_local_statistics}
\end{figure}

Fig.\ \ref{fig_local_statistics} compares the local bath-level and coupling distributions for NR1--NR4 and R1--R4 with the random-matrix references.

\subsection{Numerical results}
\label{sec_numerics}

We solve the GP equation for the vortex by discretizing real space on a square grid with spacing $0.25\,\ell$ and extending $5\,\ell$ beyond the wall to minimize boundary effects.
Then we linearize the resulting equations and construct the effective Hamiltonian \eqref{Heff} for the eight ensembles of potential configurations.
We consider $100$ realizations of each ring configuration R1--R4 and $50$ realizations of each no-ring configuration NR1--NR4, making a total of $600$ chaotic realizations.
For the ring configurations we retain $N=47$--$50$ phonons in 250 realizations and $N=146$--$161$ in the remaining 150.
For the no-ring configurations we retain $N=180$--$190$ phonons.
In all eight ensembles we use a calibration window of half-width $h_0=0.3\,E_v$ centered on $E_v$. It contains $11$--$23$ phonon levels with the ring and $12$--$20$ without.
We examine the sensitivity of the calibration to $N$ and $h$ in App.~\ref{app_calibration}.
Fig.\ \ref{fig_local_statistics} shows that the local bath-level and coupling statistics are consistent with the random-matrix references for GUE.

\begin{figure}[tb]
\centering
\includegraphics[width=\linewidth]{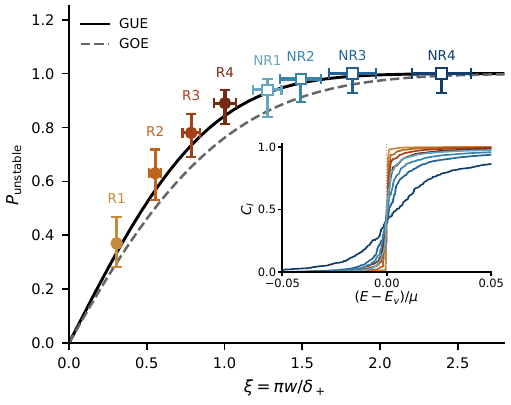}
\caption{Vortex-instability probability as a function of the estimated coupling $\xi=\pi w/\delta_+$.
Filled circles show ring configurations R1--R4 (100 cavities each) and open squares show no-ring configurations NR1--NR4 (50 each).
Points give the directly computed BdG instability fraction and ensemble-mean coupling, the error bars show 95\% Wilson confidence intervals for the instability fraction and cavity-to-cavity standard deviations for $\xi$.
Inset: cumulative imaginary-pole balance $C_I(\varepsilon)=\sum_{E_j-E_v\le\varepsilon}|v_j|^2/[(E_v-E_j)^2+\gamma^2]$ versus bath-energy detuning from each cavity's vortex real contribution to the energy $E_v$.
Here $\varepsilon$ is the detuning cutoff and $\gamma=\mathrm{Im}\,z>0$.
The concentration of this balance near zero detuning indicates which bath levels contribute to the instability.}
\label{fig_punstable}
\end{figure}

We test the predictive power of the random-matrix model by comparing the RMT prediction \eqref{Pkappais1} against the directly computed BdG instability probability with respect to the effective coupling $\xi=\pi w/\delta_+$. Estimates of $w$ and $\delta_+$ are obtained from the local calibration window of each realization.
Table \ref{table_ensembles} lists the number of unstable realizations $N_{\rm u}$, the ensemble-mean coupling $\langle\xi\rangle$, and the instability probability $P_{\rm unstable}$, which we show in Fig.\ \ref{fig_punstable}.
The inset shows the cumulative imaginary-pole balance $C_I(\varepsilon)$, indicating which bath levels contribute to the instability.
As expected, the low-coupling regime that we achieve with the ring-barrier configurations is dominated by a few bath levels near the core mode, while the high-coupling regime of the no-ring configurations is dominated by many bath levels.

Estimating the mean level spacing $\delta_+$ and the root-mean-square coupling $w$ is the main numerical challenge.
This is because the phonon spectrum is not uniform and even phonons that are far detuned from the core mode may be strongly coupled to it, especially in the ring-barrier configurations.
For the NR configurations we chose parameters such that simulations may comfortably include a large number of phonon modes.
For the R configurations we chose parameters such that the core mode is as far detuned from the resonant phonon modes created by the ring barrier, such that we can reliably estimate the local mean level spacing and root-mean-square coupling.
We describe our calibration procedure in App.\ \ref{app_calibration}.

\begin{figure}[tb]
\centering
\includegraphics[width=\linewidth]{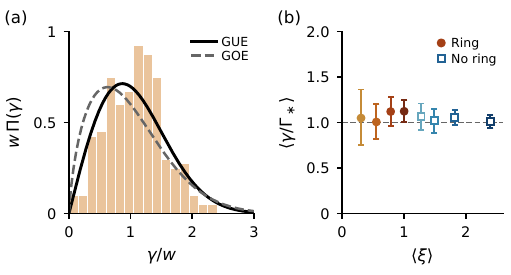}
\caption{Vortex decay rates from the BdG calculation. (a) Distribution of $\gamma/w$ pooled over the 267 unstable realizations of R1--R4. The solid curve is the $\beta=2$ RMT result evaluated at each configuration's $\langle\xi\rangle$ and weighted by its number of unstable realizations. The dashed curve is the $\beta=1$ RMT result in the weak-coupling limit. (b) Mean of $\gamma/\Gamma_\ast$ over stable and unstable realizations for the ring (filled circles) and no-ring (open squares) configurations. Error bars indicate 95\% bootstrap confidence intervals. The dashed line is the bulk-limit prediction \eqref{Egamma}. Both panels use the per-realization calibration described in Appendix \ref{app_calibration}.}
\label{fig_gamma}
\end{figure}

Figure~\ref{fig_gamma} shows the distribution of decay rates for unstable vortices and the mean decay rate including stable realizations.

\begin{table}
\begin{tabular}{ccccc}
\hline\hline
Configuration & $N_{\rm u}/N_{\rm tot}$ & $\langle\xi\rangle$ & $P_{\rm unstable}$ & $\operatorname{erf}\langle\xi\rangle$\\
\hline
R1 & 37/100 & 0.307 & 0.37 & 0.335\\
R2 & 63/100 & 0.554 & 0.63 & 0.567\\
R3 & 78/100 & 0.786 & 0.78 & 0.733\\
R4 & 89/100 & 1.003 & 0.89 & 0.844\\
NR1 & 47/50 & 1.276 & 0.94 & 0.929\\
NR2 & 49/50 & 1.491 & 0.98 & 0.965\\
NR3 & 50/50 & 1.823 & 1.00 & 0.990\\
NR4 & 50/50 & 2.397 & 1.00 & 0.999\\
\hline\hline
\end{tabular}
\caption{Production ensembles and instability probabilities. $N_{\rm u}$ of the $N_{\rm tot}$ realizations are unstable according to the direct BdG calculation. The coupling $\langle\xi\rangle$ is the ensemble mean of the local estimates. The last column evaluates the GUE prediction at that mean, as in Fig.\ \ref{fig_punstable}; it is not an average of predictions over individual cavities. Fig.\ \ref{fig_punstable} shows 95\% Wilson intervals for the probabilities and cavity-to-cavity standard deviations for $\xi$.}
\label{table_ensembles}
\end{table}

\section{Conclusion}
\label{sec_conclusion}

In conclusion, we have developed a random-matrix theory for the dynamical instability of a quantized vortex in a Bose-Einstein condensate with chaotic phonon dynamics. The theory is built on the pseudo-Hermitian counterpart of the doorway model: a single level of negative Krein signature (the precession mode of the vortex core) coupled to a dense spectrum of levels of positive signature (the phonon modes). The change in sign of the pseudo-Hermitian metric changes the physics qualitatively. Levels of opposite signature attract (no level repulsion), and a close encounter has two possible outcomes: Either the vortex mode survives as a single real eigenvalue, or it collides with a phonon level and acquires a decay rate $\gamma$.

The statistics of this collision is governed by a single parameter, the ratio $\Gamma_\ast/\delta_+=\xi^2/\pi$ of the golden-rule width of the vortex mode and the phonon level spacing. In a large trap ($\Gamma_\ast\gg\delta_+$) the phonon spectrum is effectively continuous, the vortex is unstable with near certainty and $\gamma$ self-averages to $\Gamma_\ast$, with relative fluctuations of order $1/\xi$. In a small trap the discreteness of the spectrum can protect the vortex: For $\beta=2$ it remains dynamically stable with probability $\operatorname{erfc}(\xi)$, and if it is unstable the decay rate has large sample-to-sample fluctuations, described by the distribution \eqref{Pgammacrossover}. The two regimes are tied together by the sum rule of App.\ \ref{app_Egamma}, according to which the ensemble-averaged decay rate equals the golden-rule value irrespective of the coupling strength and of the symmetry class.

The numerical solution of the BdG equation for a vortex in an irregularly shaped trap supports the RMT model. With the two parameters $w$ and $\delta_+$ determined independently, trap by trap, the instability probability follows the predicted dependence on $\xi$ through the crossover from weak to strong coupling, up to $\Gamma_\ast/\delta_+\approx 1.8$ (Fig.\ \ref{fig_punstable}), the decay rates of the unstable vortices are roughly distributed as predicted [Fig.\ \ref{fig_gamma}(a)], and the mean decay rate is close to the value required by the sum rule [Fig.\ \ref{fig_gamma}(b)].

The agreement is not perfect: In the four weakly coupled ensembles (the traps with a ring barrier) the fraction of unstable vortices lies systematically above $\operatorname{erf}(\xi)$.
Despite the fact that we chose the barrier parameters to keep the resonant phonon band sufficiently far detuned from the core mode, it may modify the imaginary part of the vortex energy in two ways.
On the one hand, they may directly hybridize with the vortex mode and thereby change its decay rate, which as we discussed earlier is not significant.
On the other hand, they may change the real part of the vortex energy and thereby modify its coupling to the nearby phonons.
The latter effect may systematically shift the resulting decay rate distribution away from the RMT prediction.
The traps that we could simulate are not deep in the regime of validity of RMT --- the density of states and the coupling strength vary with energy on the scale of the calibration window, and the phonon spectrum is in the crossover between GOE and GUE --- so we find it reassuring that a comparison without any fit parameter works as well as it does.

\acknowledgments

We thank Anton Akhmerov and Jens Bardarson for helpful discussions on the analysis of the numerical simulations.
This research was supported by the Netherlands Organisation for Scientific Research (NWO/OCW), as part of Quantum Limits (grant ID 10.61686/EBSOG21615).\\
We used Claude Opus/Fable and GPT Astra as an interactive tool to explore the topic and for help with coding. Access to these large language models was provided through OpenAI's ChatGPT for Academic Researchers program and Anthropic's Claude Team plan for scientists.\\
Computer codes and data sets are available at a Zenodo repository: \href{https://doi.org/10.5281/zenodo.25292588}{doi:10.5281/zenodo.25292588}.

\appendix

\section{Derivation of the decay rate distribution}
\label{app_crossover}

\subsection{Change of basis}

We seek the probability density function of the decay rate ${y}>0$ of the anomalous mode, which is an eigenstate $\psi={u\choose 1}$ with eigenvalue $z=x+i{y}$ and zero pseudo-norm, $|u|^2=1$, of the Hamiltonian
\begin{equation}
H=\begin{pmatrix}H_+ & W\\ -W^\dagger & 0\end{pmatrix}.\label{eq:H}
\end{equation}
There is a single anomalous mode ($\kappa=1$) and the zero of energy is shifted so that $E_a=0\Rightarrow H_-=0$. The $N\times N$ Hermitian matrix $H_+$ and the length $N$ vector $W$ are complex, taken from the Gaussian ensemble (GUE, $\beta=2$),
\begin{equation}
P(H_+,W)dH_+dW\propto e^{-\operatorname{Tr}H_+^2/2\sigma^2-W^\dagger W/w^2}\,dH_+dW.
\label{eq:measure}
\end{equation}
The set $\{H_+,W\}$ contains $N^2+2N$ real variables. 

The key step that enables the calculation is the change to a basis where $\psi={u\choose 1}$ is the first basis vector. The matrices $H_+$ and $W$ are unitarily transformed into
\begin{equation}
\tilde{H}_+=U^\dagger H_+U=
\begin{pmatrix}
2x&v^\dagger\\
v&B
\end{pmatrix},
\;\;
\tilde{W}=U^\dagger W=\begin{pmatrix}- z^\ast\\-v\end{pmatrix}.
\label{eq:coordinates}
\end{equation}
Here $U$ is an $N\times N$ unitary matrix with first column $u$ (no need to specify it further), $B$ is a $(N-1)\times(N-1)$ Hermitian matrix, and $v$ is a complex length $N-1$ vector. Check that, with $e_1={1\choose 0}$ the first basis vector, $\tilde{H}_+e_1+\tilde{W}={{2x-z^\ast}\choose {v-v}}=ze_1$ and $-\tilde{W}^\dagger e_1=z$.

The measure in the new basis is 
\begin{equation}
\begin{split}
&d\tilde{H}_+\,d\tilde{W}=Jd x\,d{y}\,dB\,dv\,d\Omega(u),\\
&J=2{y}\,|\det(z-B)|^2,
\end{split}
\label{eq:jacobian}
\end{equation}
with $d\Omega(u)$ the surface measure of the complex unit $N$-sphere. The Jacobian $J$ is computed as follows.

We consider the variations in the new basis,
\begin{equation}
\begin{split}
&\delta H= U^\dagger dH_+U=d\tilde H_++[A,\tilde H_+],\\
&\delta W= U^\dagger dW=d\tilde W+A\tilde W,\;\; A= U^\dagger dU.
\end{split}
\label{variation}
\end{equation}
The anti-Hermitian matrix $A=-A^\dagger$ has the general form
\begin{equation}
A=\begin{pmatrix} i\,d\varphi & -d\zeta^\dagger\\ d\zeta & dA'\end{pmatrix},\label{Adef}
\end{equation}
with $d\varphi$ real, $d\zeta$ a complex vector of length $N-1$, and $dA'$ anti-Hermitian. The displacement $du$ of the eigenvector on the unit sphere is the first column of $dU$, hence
\begin{equation}
du=dU{1\choose 0}=UA{1\choose 0}=U{{id\varphi}\choose{d\zeta}}.
\end{equation}

Substitution of Eq.\ \eqref{eq:coordinates} into Eq.\ \eqref{variation} gives, block by block,
\begin{subequations}\label{blockbyblock}
\begin{align}
\delta H_{11}={}&2\,dx-2\operatorname{Re}(d\zeta^\dagger v),\\
\delta H_{\perp1}={}&\delta H_{1\perp}^\dagger\nonumber\\
={}&dv+(2x-B)\,d\zeta-i\,d\varphi\,v+dA'\,v,\\
\delta H_{\perp\perp}={}&dB+d\zeta\,v^\dagger+v\,d\zeta^\dagger+[dA',B],\\
\delta W_1={}&-dz^*-i\,d\varphi\,z^*+d\zeta^\dagger v,\\
\delta W_\perp={}&-dv-z^*d\zeta-dA'\,v,
\end{align}
\end{subequations}
where the index $\perp$ refers to the $N-1$ components orthogonal to the first basis vector. Eq.\ \eqref{blockbyblock} defines a real-linear map ${\cal M}$ of rank $N^2+2N$ from $(dx,d{y},dB,dv,d\zeta,d\varphi)$ to $(\delta H,\delta W)$; the Jacobian \eqref{eq:jacobian} is the absolute value of its determinant.

The determinant is unchanged if we add a multiple of one variation to another. Two such operations,
\begin{equation}
\begin{split}
&\delta W_\perp+\delta H_{\perp1}=(z-B)\,d\zeta-i\,d\varphi\,v,\\
&\delta H_{11}+2\operatorname{Re}\delta W_1=-2{y}\,d\varphi,
\end{split}
\end{equation}
eliminate $dv$, $dx$, $dA'$, and the $d\zeta^\dagger v$ terms. Ordering the variations as
$(\operatorname{Re}\delta W_1,\,\operatorname{Im}\delta W_1,\,\delta H_{\perp\perp},\,\delta H_{\perp1},\,\delta W_\perp+\delta H_{\perp1},\,\delta H_{11}+2\operatorname{Re}\delta W_1)$
and the variables as $(dx,\,d{y},\,dB,\,dv,\,d\zeta,\,d\varphi)$, the matrix of the linear map is block upper-triangular,
\begin{equation}
{\cal M}=\begin{pmatrix}
-1&0&0&0&\ast&\ast\\
0&1&0&0&\ast&\ast\\
0&0&\openone&0&\ast&\ast\\
0&0&0&\openone&\ast&\ast\\
0&0&0&0&z-B&\ast\\
0&0&0&0&0&-2{y}
\end{pmatrix},
\end{equation}
where the entries marked $\ast$ do not enter in the determinant. The block $z-B$ acts on the complex differential $d\zeta$ as a real map with determinant $\det(z-B)\det(z-B)^\ast=|\det(z-B)|^2$, resulting in the Jacobian \eqref{eq:jacobian} (with $d\Omega(u)=d\varphi \,d\zeta$).

The factor $|\det(z-B)|^2=\prod_{n=1}^{N-1} |z-b_n|^2$, with $b_n$ an eigenvalue of $B$, expresses the \textit{quadratic} level repulsion between the anomalous mode and the $N-1$ normal modes. The factor $2{y}$ in the Jacobian expresses the \textit{linear} repulsion between complex conjugate anomalous modes at $x\pm i{y}$. A similar difference between quadratic repulsion of independent complex eigenvalues and linear repulsion of complex conjugate eigenvalues appears in the real Ginibre ensemble \cite{handbook}.

\subsection{Complex eigenvalue density}

The probability density function of the complex eigenvalue $\omega+i\gamma$ of the anomalous mode is defined by
\begin{equation}
P(\omega,\gamma)=\int dH_+ \int dW P(H_+,W)\delta(\omega-x)\delta(\gamma-y).
\end{equation}
In the new basis, this becomes
\begin{equation}
\begin{aligned}
&P(\omega,\gamma)\propto\int dx\,\int dy\,\int dB\,\int dv\,\int d\Omega(u)\,2y\\
&\quad\times|\det(x+iy-B)|^2\,\delta(\omega-x)\delta(\gamma-y)\\
&\quad\times\exp\biggl[-\frac{2x^2}{\sigma^2}-\frac{x^2+y^2}{w^2}
-\frac{\operatorname{Tr}B^2}{2\sigma^2}\\
&\hspace{5em}{}-\left(\frac1{\sigma^2}+\frac1{w^2}\right)v^\dagger v\biggr]\\
&\quad\propto\gamma\,e^{-2\omega^2/\sigma^2-(\omega^2+\gamma^2)/w^2}\\
&\quad\times\int dB\,e^{-\operatorname{Tr}B^2/2\sigma^2}\,|\det(\omega+i\gamma-B)|^2,
\end{aligned}
\end{equation}
omitting the normalization constant.

What remains to calculate is the average of $\det(\omega+i\gamma-B)\det(\omega-i\gamma-B)$ over the $(N-1)\times (N-1)$ matrix $B$ in the GUE. This expectation value of the product of two characteristic polynomials is known from RMT \cite{Bre00}. In the large-$N$ limit and for $|\omega|\ll\sigma$ in the bulk of the spectrum it tends to
\begin{equation}
\mathbb{E}[|\det(\omega+i\gamma-B)|^2]\propto \frac{\sinh(2\pi\gamma/\delta_+)}{2\pi\gamma/\delta_+},
\end{equation}
omitting a $\gamma$-independent prefactor. Here $\delta_+=\pi\sigma/\sqrt N$ is the mean level spacing for $N\gg 1$. The resulting eigenvalue density is
\begin{equation}
P(\omega,\gamma)\propto
e^{-(\omega^2+\gamma^2)/w^2}\sinh(2\pi\gamma/\delta_+),
\end{equation}
which is Eq.\ \eqref{Pzcrossover} from the main text.

\section{Proof that the mean decay rate equals the golden rule width}
\label{app_Egamma}

The mean decay rate \eqref{Egamma}, averaged over both stable modes ($\gamma=0$) and unstable modes ($\gamma>0$), equals the golden rule width $\Gamma_*=\pi w^2/\delta_+$ for all coupling strengths. This was derived for $\beta=2$ but actually holds more generally, as we now show.

\subsection{Sum rule for decay rates}

We introduce a scalar parameter $E$ in the pseudo-Hermitian Hamiltonian \eqref{eq:model} (for arbitrary integer $\kappa$),
\begin{equation}
H(E)=\begin{pmatrix} H_+ & W\\ -W^\dagger & E\,\openone_\kappa+H_-\end{pmatrix}.
\label{eq:drmodel}
\end{equation}
As before, $H_+$ and $H_-$ are Hermitian matrices, of dimension $N\times N$ and $\kappa\times\kappa$, respectively, and $W$ is an $N\times \kappa$ matrix. We do not specify an ensemble, each matrix may be real or complex. 

The first step is to take a complex $E=x+iy$ in the upper half of the complex plane, $y>0$, and to show that the eigenvalues $\varepsilon$ of $H(E)$ split into two sets: set 1 with $\operatorname{Im}\varepsilon\geq y$ and set 2 with $\operatorname{Im}\varepsilon\leq 0$.

To see this, we consider the right eigenvector ${u\choose v}$ of $H(x+iy)$ with eigenvalue $\varepsilon$. We may assume that $\|u\|$ and $\|v\|$ are both nonzero, otherwise we would be dealing with a decoupled level that will not contribute to the decay rates. From $H{u\choose v}=\varepsilon{u\choose v}$ we find that
\begin{equation}
\begin{split}
&\operatorname{Im}\varepsilon\|u\|^2=\operatorname{Im}(u^\dagger Wv),\\
&\operatorname{Im}\varepsilon\|v\|^2=\operatorname{Im}(u^\dagger Wv)+y\|v\|^2.
\end{split}
\end{equation}
Subtraction of the equations,
\begin{equation}
\operatorname{Im}\varepsilon\|u\|^2+(y-\operatorname{Im}\varepsilon)\|v\|^2=0,
\label{eq:sumrule-gap-identity}
\end{equation}
excludes the interval $0<\operatorname{Im}\varepsilon<y$. Because the number of eigenvalues in each set cannot depend on $W$, we can send $W$ to zero and conclude that there are $\kappa$ eigenvalues in set 1 (we label them $\varepsilon_1,\varepsilon_2,\ldots \varepsilon_\kappa$) and $N$ eigenvalues in set 2 ($\varepsilon_{\kappa+1},\varepsilon_{\kappa+2},\ldots \varepsilon_{\kappa+N}$).

For large $|E|$ in the upper half-plane the eigenvalues in set 2 can be determined by perturbation theory, as the eigenvalues of the matrix
\begin{equation}
H_{\rm eff}=H_++E^{-1}WW^\dagger+{\cal O}(E^{-2}).
\end{equation}
We take the trace to find
\begin{equation}
\sum_{n=\kappa+1}^{\kappa +N}\varepsilon_n(E)=\operatorname{Tr}(H_++E^{-1}WW^\dagger)+{\cal O}(E^{-2}).
\end{equation}

The eigenvalues in set 1 sum to
\begin{align}
\Sigma(E)={}&\sum_{n=1}^\kappa\varepsilon_n(E)=\operatorname{Tr}H(E)-\sum_{n=\kappa+1}^{\kappa+N}\varepsilon_n(E)\nonumber\\
={}&\operatorname{Tr}H_-+ \kappa E-E^{-1}\operatorname{Tr}WW^\dagger+{\cal O}(E^{-2}).
\end{align}
We integrate the function
\begin{align}
g(E)={}&\Sigma(E) - \kappa E - \operatorname{Tr}H_-\nonumber\\
={}&-E^{-1}\operatorname{Tr}WW^\dagger+{\cal O}(E^{-2})
\end{align}
over a closed contour ${\cal C}$ in the upper half-plane, consisting of the line segment $(-R+iy, R+iy)$ and a large semicircular arc $C_R$. The function $g(E)$ is analytic in the upper half-plane, even though individual eigenvalues in set 1 may collide with each other. This follows from the gap in the spectrum: For $\operatorname{Im}E>0$ the eigenvalues in set 1 are separated from those in set 2 by the strip $0<\operatorname{Im}\varepsilon<\operatorname{Im}E$, so the Riesz projector
\begin{equation}
P_1(E)=\oint_\Gamma\frac{dz}{2\pi i}\,\bigl[z-H(E)\bigr]^{-1}
\end{equation}
onto the eigenspace of set 1 (with $\Gamma$ a contour that encloses set 1 and no eigenvalue from set 2) depends analytically on $E$, and hence so does $\Sigma(E)=\operatorname{Tr}[H(E)P_1(E)]$. The contour integral of $g(E)$ over ${\cal C}$ therefore equals zero. In the limit $R\rightarrow\infty$, $y\downarrow 0^+$ we thus find
\begin{align}
&\int_{-\infty}^\infty \left(\Sigma(E+i0^+) - \kappa E - \operatorname{Tr}H_- \right) dE  \nonumber\\
&\qquad \qquad =\lim_{R\rightarrow\infty} \int_{C_R} E^{-1}\operatorname{Tr}WW^\dagger \,dE\nonumber\\
&\qquad \qquad = i\pi \operatorname{Tr} WW^\dagger.
\end{align}
The integral over the real axis is the symmetric limit of the integral from $-R$ to $R$. (This matters only for the real part of the integrand, which decays as $1/E$; the imaginary part vanishes identically for sufficiently large $|E|$, when the anomalous levels lie outside of the spectrum of $H_+$.)

Taking the imaginary part, defining $\Gamma(E)=\operatorname{Im}\Sigma(E)$, we obtain the sum rule
\begin{equation}
\int_{-\infty}^\infty \Gamma(E+i0^+)\, dE = \pi \operatorname{Tr}WW^\dagger.
\end{equation}
The imaginary infinitesimal $0^+$ selects the positive decay rate. With the definition $\gamma_n(E)=\max[0,\operatorname{Im}\varepsilon_n(E)]$ we may omit it and include all $N+\kappa$ eigenvalues in the sum,
\begin{equation}
 \int_{-\infty}^\infty \sum_{n=1}^{\kappa+N} \gamma_n(E)\, dE =\pi \operatorname{Tr}WW^\dagger .
 \label{finalsumrule}
\end{equation}
 
A check for $\kappa=1$, $N=1$: the matrix ${{a\quad w}\choose{-w^\ast\,E}}$ has eigenvalues $\tfrac{1}{2}(a+E)\pm\tfrac{1}{2}\sqrt{(E-a)^2-4|w|^2}$, and 
\begin{equation}
\int_{a-2|w|}^{a+2|w|} \tfrac{1}{2}\sqrt{4|w|^2-(E-a)^2}\,dE=\pi |w|^2.
\end{equation}

\subsection{Mean decay rate}

The sum rule \eqref{finalsumrule} holds for each realization of $H_+$, $H_-$, and $W$. To convert it into a statement about the mean decay rate we proceed as follows.

Let $E=x+iY$ lie inside the contour ${\cal C}$ (so $Y>y>0$) and apply Cauchy's integral formula to $g(E')/(E'-E)$, which has a pole inside the contour, and to $g(E')/(E'-E^\ast)$, which has none:
\begin{equation}
g(E)=\oint_{\cal C}\frac{dE'}{2\pi i}\,\frac{g(E')}{E'-E},\;\; 0=\oint_{\cal C}\frac{dE'}{2\pi i}\,\frac{g(E')}{E'-E^\ast}.
\label{eq:drcauchy}
\end{equation}
The arc $C_R$ contributes nothing for $R\to\infty$, since $g(E')={\cal O}(1/R)$ there, and on the line segment we take $y\downarrow0^+$ as before. Subtracting the two equations we obtain the Poisson representation
\begin{equation}
g(x+iY)=\frac{1}{\pi}\int_{-\infty}^{\infty}\frac{Y\,g(t+i0^+)}{(t-x)^2+Y^2}\,dt .
\label{eq:drpoisson}
\end{equation}

We define the total decay rate
\begin{equation}
\gamma_{\rm tot}(t)=\operatorname{Im}g(t+i0^+)=\sum_{n=1}^{\kappa+N} \gamma_n(t),
\end{equation}
and take the imaginary part of both sides of Eq.\ \eqref{eq:drpoisson},
\begin{equation}
\operatorname{Im}g(x+iY)=\frac{1}{\pi}\int_{-\infty}^{\infty}\frac{Y\gamma_{\rm tot}(t)}{(t-x)^2+Y^2}\,dt.
\label{eq:drwindow}
\end{equation}
 The right-hand-side is the total decay rate averaged over a Lorentzian window of width $Y$ around $x$, while the left-hand-side is given by the eigenvalues of $H(x+iY)$ in set 1,
\begin{equation}
\operatorname{Im}g(x+iY)=\sum_{n=1}^{\kappa}\operatorname{Im}\varepsilon_n(x+iY)-\kappa Y .
\label{eq:drImg}
\end{equation}

While the sum rule \eqref{finalsumrule} is exact for any finite $N$, the result for the mean decay rate that we derive next is asymptotic: It holds in the bulk limit $N\rightarrow\infty$ at fixed $\kappa$ and fixed $\xi=\pi w/\delta_+$.

We take expectation values for $x=0$ in the bulk of the spectrum and choose $Y$ such that $\delta_+\ll Y\ll\Delta_+$, with $\Delta_+\simeq N\delta_+$ the band width of $H_+$. Bulk stationarity gives $\mathbb{E}[\gamma_{\rm tot}(t)]= \mathbb{E}[\gamma_{\rm tot}(0)]$ for $|t|\lesssim L$, provided that $L\ll\Delta_+$. The tails $|t|>L$ of the Lorentzian in Eq.\ \eqref{eq:drwindow}, where stationarity breaks down, are controlled by the global sum rule \eqref{finalsumrule}: They contribute at most $(Y/\pi L^2)\int\gamma_{\rm tot}(t)\,dt=(Y/L^2)\operatorname{Tr}WW^\dagger$, which is smaller than $\kappa\Gamma_\ast$ by a factor of order $Y\Delta_+/L^2$. Both requirements are met if we choose $L$ in the range $\sqrt{Y\Delta_+}\ll L\ll\Delta_+$. We thus have
\begin{equation}
\mathbb{E}[\gamma_{\rm tot}(0)]=\sum_{n=1}^{\kappa}\operatorname{Im}\mathbb{E}[\varepsilon_n(iY)]-\kappa Y.\label{localsumrule}
\end{equation}

Upon elimination of the $H_+$ block from $H(E)\binom{u}{v}=\varepsilon\binom{u}{v}$ by means of $u=(\varepsilon-H_+)^{-1}Wv$, the eigenvalues in set 1 are the roots of the $\kappa\times\kappa$ secular equation
\begin{equation}
\begin{split}
&\det\bigl[\varepsilon-E-H_-+S(\varepsilon)\bigr]=0,\\
&S(\varepsilon)=W^\dagger(\varepsilon-H_+)^{-1}W,
\end{split}
\label{eq:drsecular}
\end{equation}
in the region $\operatorname{Im}\varepsilon\geq Y$. The self-energy matrix $S$ has elements, in the eigenbasis of $H_+$,
\begin{equation}
S_{\alpha\beta}(\varepsilon)=\sum_{j=1}^N\frac{W^\ast_{j\alpha}W_{j\beta}}{\varepsilon-E_j},
\label{eq:drselfenergy}
\end{equation}
with couplings $W_{j\alpha}$ that are independent, of zero mean and variance $w^2$. 

For a given set of levels $E_j$ the average over the couplings gives the mean and the variance of the self-energy (the variance requires the fourth moment of the Gaussian distribution, which is of order $w^4$),
\begin{subequations}
\label{eq:drSmean}
\begin{align}
\mathbb{E}[S_{\alpha\beta}]={}&\delta_{\alpha\beta}\,w^2\sum_{j}\frac{1}{\varepsilon-E_j}\to\delta_{\alpha\beta}\,\frac{w^2}{\delta_+}\int_{-\infty}^{\infty}\frac{dt}{\varepsilon-t}\nonumber\\
={}&-i\,\delta_{\alpha\beta}\,\frac{\pi w^2}{\delta_+}=-i\Gamma_*\,\delta_{\alpha\beta},\\
\operatorname{Var}[S_{\alpha\beta}]={}&{\cal O}(w^4)\sum_{j}\frac{1}{|\varepsilon-E_j|^2}\\
\to{\cal O}(w^4)&\,\frac{1}{\delta_+}\int_{-\infty}^{\infty}\frac{dt}{t^2+(\operatorname{Im}\varepsilon)^2}={\cal O}\Bigl(\frac{w^4}{\delta_+\operatorname{Im}\varepsilon}\Bigr). \nonumber
\end{align}
\end{subequations}
The sums over the $E_j$'s have been replaced by integrals over the bulk density $1/\delta_+$, which is allowed because the summands vary smoothly on the scale $\operatorname{Im}\varepsilon\geq Y\gg\delta_+$ of the level spacing.

Eq.\ \eqref{eq:drSmean} says that the root-mean-square fluctuation of $S(\varepsilon)$ relative to its mean is of order $\sqrt{\delta_+/Y}\ll1$. This means that $S(\varepsilon)$ self-averages,
\begin{equation}
S(\varepsilon)=-i\Gamma_*\openone_\kappa\bigl[1+{\cal O}\bigl(\sqrt{\delta_+/Y}\bigr)\bigr].
\label{eq:drSselfav}
\end{equation}
This estimate is for a given $\varepsilon$, while we need the self-energy at the roots of Eq.\ \eqref{eq:drsecular}, which are themselves random. That does not spoil the self-averaging, because $S(\varepsilon)$ varies slowly in the region $\operatorname{Im}\varepsilon\geq Y$: Its derivative is bounded by $\|dS/d\varepsilon\|\leq\|W^\dagger|\varepsilon-H_+|^{-2}W\|\simeq\Gamma_\ast/\operatorname{Im}\varepsilon\leq\Gamma_\ast/Y$, which is $\ll 1$ in the bulk limit (since $\Gamma_\ast/Y=\xi^2\delta_+/\pi Y$). The displacement of a root by the fluctuations of $S$ thus changes $S$ only in higher order.

The $\kappa$ roots of Eq.\ \eqref{eq:drsecular} then self-average to $\varepsilon_n=E+h_n+i\Gamma_*$, with $h_n$ an eigenvalue of $H_-$, so that
\begin{equation}
\sum_{n=1}^{\kappa}\operatorname{Im}\varepsilon_n(iY)=\kappa Y+\kappa\Gamma_*\bigl[1+{\cal O}\bigl(\sqrt{\delta_+/Y}\bigr)\bigr] .
\label{eq:drgY}
\end{equation}

From Eqs.\ \eqref{localsumrule} and \eqref{eq:drgY} we conclude that
\begin{equation}
\;\mathbb{E}[\gamma_{\rm tot}]=\kappa\,\Gamma_*=\kappa\pi w^2/\delta_+,
\label{eq:drmeanrate}
\end{equation}
in the bulk limit, at every coupling strength, and for both $\beta=1$ and $\beta=2$. For $\kappa=1$ this is Eq.~\eqref{Egamma}.

\begin{figure}[tb]
\centerline{\includegraphics[width=0.9\linewidth]{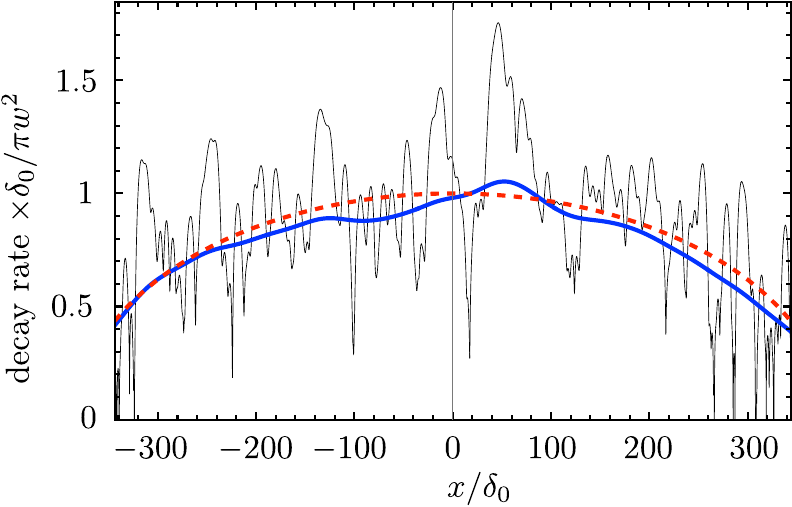}}
\caption{Numerical test of the local sum rule \eqref{Lorentzianaverage}. Black solid curve: Decay rate of the anomalous mode as a function of its bare energy $E_a=x$, for a \textit{single realization} of the random Hamiltonian \eqref{eq:model} ($\beta=2$, $N=600$, $\kappa=1$, $w=\delta_0$, with $\delta_0=\delta_+(0)$ the mean level spacing at the center of the band). The decay rate is normalized by the golden-rule width $\Gamma_\ast\equiv \pi w^2/\delta_0$ at the band center. The red dashed curve shows the local golden-rule width $\Gamma_\ast(x)/\Gamma_\ast=\delta_0/\delta(x)=\sqrt{1-(x/\Delta_+)^2}$, with $\Delta_+=2N\delta_0/\pi$ the band width of the GUE semicircle. The blue solid curve is the Lorentzian average \eqref{Lorentzianaverage} of the decay rate, over a window $Y=40\,\delta_0$.
}
\label{fig_smoothed_decayrate}
\end{figure}

If we consider a single realization rather than an ensemble average, we retain the Lorentzian average. Eqs.\ \eqref{eq:drwindow} and \eqref{eq:drImg} hold for each realization, and with Eq.\ \eqref{eq:drgY} we have
\begin{equation}
\frac{1}{\pi}\int_{-\infty}^{\infty}\frac{Y\gamma_{\rm tot}(t)}{(t-x)^2+Y^2}\,dt\approx\kappa\,\Gamma_*(x)=\frac{\kappa\pi w^2}{\delta_+(x)},\label{Lorentzianaverage}
\end{equation}
with $\delta_+(x)$ the local mean level spacing and $\delta_+(x)\ll Y\ll\Delta_+$. This is the local version of the global sum rule \eqref{finalsumrule}. Unlike the global sum rule it is not exact, but an asymptotic approximation with relative corrections of order $\sqrt{\delta_+/Y}$. We test it numerically in Fig.\ \ref{fig_smoothed_decayrate}.

\section{Reduction of the Bogoliubov--de Gennes Hamiltonian}
\label{app_reduction}

Here we describe the reduction of the Bogoliubov--de Gennes Hamiltonian to the effective model that we use for the numerical extraction of the mean-level spacing $\delta_+$ and the coupling variance $w^2$ of the phonon modes.

\subsection{Separation of the core and phonon modes}

Firstly, we use the inversion symmetry of the trap to separate the BdG Hamiltonian into even and odd sectors.
Because the vortex precession mode is even under inversion, we restrict all calculations to the even sector of the BdG Hamiltonian.

Second, following Ref.~\cite{Cas01}, we consider the Hermitian energy Hessian $M=\sigma_z{\cal H}_{\rm BdG}$ operator.
Its two negative eigenvalues correspond to perturbations that displace the vortex core in two independent directions and lower the condensate energy~\cite{Wan10}.
Since particle-hole conjugation $\mathcal C=\sigma_x\mathcal K$ commutes with $M$ and satisfies $\mathcal C^2=1$, we may choose the corresponding orthonormal eigenvectors to satisfy $\mathcal Cq_i=q_i$. These then take the form
\begin{equation*}
M q_i=\lambda_i q_i,\qquad
q_i=\begin{pmatrix}\delta\Psi_i\\ \delta\Psi_i^\ast\end{pmatrix},
\qquad i=1,2,
\end{equation*}
where $\delta\Psi_i$ is the linearized perturbation of the condensate wave function and both eigenvectors $q_i$ have zero pseudo-norm.
We choose the sign of $q_2$ such that $\langle q_1|\sigma_z|q_2\rangle=i|\langle q_1|\sigma_z|q_2\rangle|$.
We then express the metric $\sigma_z$ in the basis of $q_1,q_2$, diagonalize it, and find the resulting core modes $\psi_{\rm c}$ and $\bar\psi_{\rm c}$:
\begin{equation}
\psi_{\rm c}=\frac{q_1+iq_2}{\sqrt{2|\langle q_1|\sigma_z|q_2\rangle|}},\qquad
\bar\psi_{\rm c}=\frac{q_1-iq_2}{\sqrt{2|\langle q_1|\sigma_z|q_2\rangle|}},
\label{eq:core_pair}
\end{equation}
which are particle-hole conjugates of pseudo-norm $-1$ and $+1$, respectively.
Our goal is to write an effective Hamiltonian for the former.
Since the two negative eigenvalues are not necessarily degenerate, the core modes generally remain coupled through the off-diagonal matrix element $\langle\psi_{\rm c}|M|\bar\psi_{\rm c}\rangle$, which we retain in the reduction.
In all 600 realizations we verify that $M$ has exactly two negative eigenvalues in the even sector and that the metric restricted to the negative subspace of $M$ has one positive and one negative eigenvalue, both of absolute value larger than $0.35$.

Third, we define the projector onto the phonon subspace as
\begin{equation}
P=1-B(B^\dagger\sigma_z B)^{-1}B^\dagger\sigma_z,
\label{eq:phonon_projector}
\end{equation}
where $B=(\psi_{\rm c},\bar\psi_{\rm c})$ and use it to project the BdG Hamiltonian $P{\cal H}_{\rm BdG}P$.
By sparse diagonalization of $P{\cal H}_{\rm BdG}P$, we obtain the $N$ positive-energy phonons nearest to the bare core energy $E_a^{\rm bare}$ and retain them together with their particle-hole conjugates.

\subsection{Self-energy of the omitted phonons}
\label{sec:omitted_phonons}

Because phonons outside the retained spectrum can shift the vortex core energy, we incorporate their effect by means of a self-energy $\Sigma(\varepsilon)$.
We eliminate these phonons by taking the Schur complement of $M-\varepsilon\sigma_z$ with respect to the omitted modes.
This gives the energy-dependent eigenvalue problem
\begin{equation}
[M_R+\Sigma(\varepsilon)]x=\varepsilon \eta_Rx,
\label{eq:retained_pencil}
\end{equation}
where $x$ contains the amplitudes in the basis $Z=(\psi_1,\ldots,\psi_N,\bar\psi_1,\ldots,\bar\psi_N,\psi_{\rm c},\bar\psi_{\rm c})$.
The energy Hessian and metric restricted to this basis are $M_R=Z^\dagger MZ$ and $\eta_R=Z^\dagger\sigma_z Z=\operatorname{diag}(I_N,-I_N,-1,1)$, respectively.
Since the phonons diagonalize the projected BdG Hamiltonian $P{\cal H}_{\rm BdG}P$, the omitted phonons couple only to the two core modes.
The only nonzero block of $\Sigma$ is therefore the lower-right $2\times 2$ core block,
\begin{equation}
\Sigma_{\rm c}(\varepsilon)=
\sum_{j\in{\rm omitted}}
\frac{s_j\bm v_j\bm v_j^\dagger}{\varepsilon-E_j^{\rm bare}},
\label{eq:omitted_phonons}
\end{equation}
where the sum includes omitted phonons of both positive and negative pseudo-norm.
Here $E_j^{\rm bare}$ and $s_j=\pm1$ are the energy and pseudo-norm of the phonon mode $\psi_j$, and $\bm v_j=B^\dagger M\psi_j$ contains its couplings to the two core modes.

Since the phonons near the bare core energy $\varepsilon_0=E_a^{\rm bare}$ are retained explicitly, the self-energy varies smoothly near $\varepsilon_0$.
Expanding Eq.~\eqref{eq:omitted_phonons} to first order in $\varepsilon-\varepsilon_0$ and substituting into Eq.~\eqref{eq:retained_pencil}, we obtain
\begin{equation}
\widetilde Mx=\varepsilon\widetilde{\eta}x,
\label{eq:linearized_pencil}
\end{equation}
with
\begin{equation}
\begin{split}
\widetilde M&=M_R+\Sigma(\varepsilon_0)-\varepsilon_0\Sigma'(\varepsilon_0),\\
\widetilde{\eta}&=\eta_R-\Sigma'(\varepsilon_0).
\end{split}
\label{eq:corrected_hessian_metric}
\end{equation}
The omitted phonons thus shift the core energy, while the correction $-\Sigma'(\varepsilon_0)$ to the metric accounts for their contribution to the pseudo-norm.

\subsection{Reduction to a single anomalous mode}
\label{sec:single_anomalous_mode}

Finally, to construct the effective Hamiltonian \eqref{Heff} we reduce the $2(N+1)$-dimensional eigenvalue problem \eqref{eq:linearized_pencil} to a single anomalous mode coupled to $N$ phonons, all of which have a positive real part of the energy.
This includes both members of the complex-conjugate pair $\omega_0\pm i\gamma$ when the vortex is unstable.
We define the orthonormal basis of the positive-energy subspace as $Q$, and project the corrected Hessian and metric onto this subspace:
\begin{equation}
M_+=Q^\dagger\widetilde MQ,\qquad
\eta_+=Q^\dagger\widetilde{\eta}Q.
\label{eq:positive_hessian_metric}
\end{equation}
The restricted metric $\eta_+$ has one negative and $N$ positive eigenvalues.

We project the bare core mode $\psi_{\rm c}$ onto this subspace using the corrected metric $\widetilde\eta$, and normalize the resulting mode $\widetilde\psi_{\rm c}$ to $\widetilde\psi_{\rm c}^\dagger\eta_+\widetilde\psi_{\rm c}=-1$.
Similarly, we restrict $M_+$ and $\eta_+$ to the phonon subspace orthogonal to $\widetilde\psi_{\rm c}$ in the metric $\eta_+$.
We solve the resulting generalized eigenvalue problem to obtain the phonon energies $E_j$ and eigenvectors $\widetilde\psi_j$, normalized to $\widetilde\psi_i^\dagger \eta_+\widetilde\psi_j=\delta_{ij}$.
In the basis $(\widetilde\psi_1,\ldots,\widetilde\psi_N,\widetilde\psi_{\rm c})$ the metric is $\eta=\operatorname{diag}(I_N,-1)$.
Multiplication of the energy Hessian by this metric gives the effective Hamiltonian \eqref{Heff}, with
\begin{equation}
\varepsilon_a=-\widetilde\psi_{\rm c}^\dagger M_+\widetilde\psi_{\rm c},\qquad
u_j=\widetilde\psi_j^\dagger M_+\widetilde\psi_{\rm c}.
\label{eq:effective_core_couplings}
\end{equation}
The minus sign in $\varepsilon_a$ follows from the negative pseudo-norm of the core mode.

\subsection{Validation of the effective Hamiltonian}
\label{sec:validation_effective_Hamiltonian}

We validate the construction of the effective Hamiltonian by comparing the effective Hamiltonian against the full BdG Hamiltonian for 600 realizations of the trap.
For the ring ensembles R1--R4 we launch two sets of calculations where we request 50 and 200 eigenvalues nearest to $E_a^{\rm bare}$, respectively, and retain $N=47$--$50$ and $N=146$--$161$ positive-energy phonons.
Without the ring we request 256 eigenvalues and retain $N=180$--$190$ phonons.
The number $N$ varies because the eigensolver also returns negative-energy modes.
For each realization, we compute the decay rates $\gamma_{\rm eff}$ and $\gamma_{\rm BdG}$ obtained from the effective and full BdG Hamiltonians, respectively, and classify a vortex as unstable if $\gamma>10^{-7}\mu$.
In all realizations the stability of the vortex is correctly predicted by the effective Hamiltonian, and the sum rule \eqref{finalsumrule} holds to numerical precision.
For the 463 vortices unstable in the full BdG calculation, the median and 95th percentile of $|\gamma_{\rm eff}-\gamma_{\rm BdG}|/w$ are $0.0024$ and $0.017$, respectively.

\section{Calibration of the RMT parameters}
\label{app_calibration}

\begin{figure}[tb]
\centering
\includegraphics[width=\linewidth]{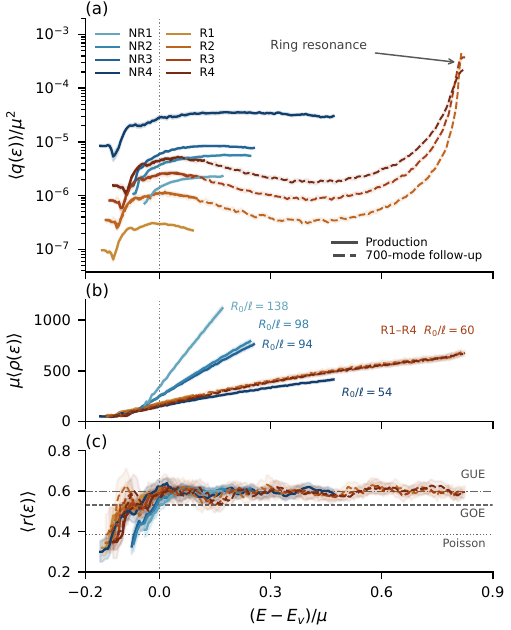}
\caption{Energy dependence of (a) the mean squared coupling $\langle|u_j|^2\rangle$, (b) the density of states and (c) the mean adjacent-gap ratio $\langle r\rangle$ (sliding windows of full width $0.04\,\mu$), as a function of the detuning from the core energy. Solid curves: production ensembles; dashed curves: 47 unstable realizations of R2--R4 with $700$ eigenmodes requested per realization. The arrow marks the coupling enhancement set by the ring barrier. Horizontal dashed lines in (c): Poisson, GOE and GUE values of $\langle r\rangle$.}
\label{fig_spectral_profiles}
\end{figure}

\begin{figure}[tb]
\centering
\includegraphics[width=\linewidth]{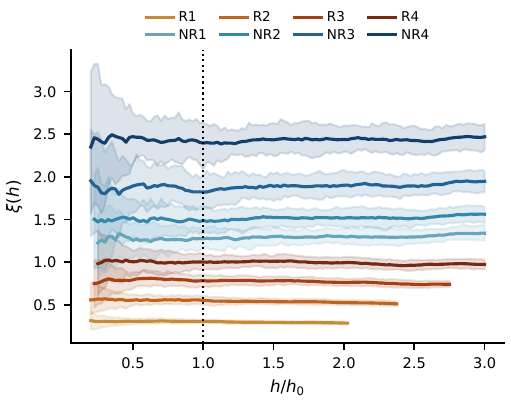}
\caption{Coupling estimate $\xi(h)=\pi w(h)/\delta_+(h)$ as a function of the window half-width $h$, relative to the primary value $h_0$ (dotted line). Curves are ensemble means and shading spans the 10th--90th percentiles across realizations. We show only windows covered by the computed spectrum in every realization and containing at least two phonon levels in each.}
\label{fig_calibration_window}
\end{figure}

The random-matrix model assumes a constant level spacing $\delta_+$ and coupling variance $w^2$, but in the trap both depend on energy. Fig.\ \ref{fig_spectral_profiles} shows this dependence as a function of the detuning from the core energy $E_v$, averaged over each ensemble with every realization.
Because we include far away phonon modes via their self-energy shift, our first requirement is that the coupling $\langle|u_j|^2\rangle$ be approximately constant over the energy window used to calibrate the RMT parameters, as shown in panel (a).
The far-detuned phonons that are resonant with the disk enclosed by the barrier are responsible for the sharp rise of $\langle|u_j|^2\rangle$ towards $0.8\,\mu$, so we check that these phonons do not contribute significantly to the mean decay rate.
Panels (b) and (c) show the phonon density of states, which grows linearly with energy as expected for a 2D phonon spectrum, and their mean adjacent-gap ratio $\langle r\rangle$.

Whether mean adjacent-gap ratio approaches the GOE value $0.53$ or the GUE value $0.60$ depends on two dimensionless numbers.
The first is $kR=ER/\mu\ell$, the number of phonon wavelengths across the cavity at energy $E$.
For $kR\lesssim4$ the gap ratio is Poisson-like, which is why $\langle r\rangle$ drops at the lowest energies in panel (c). For larger $kR$ it rises to Wigner-Dyson values.
The second is the crossover parameter $p_c\propto(E/\mu)(kR)^{1/2}$ of Sec.\ \ref{sec_symmetry}, which measures the time-reversal symmetry breaking by the vortex flow.
In our simulations we aimed for $kR\approx9$--$10$ in all ensembles, such that $\langle r\rangle$ near the core is close to the GUE value without significant numerical cost.

Because both $\langle|u_j|^2\rangle$ and the density of states vary, we calibrate $\delta_+$ and $w$ in a window around the core energy, Eq.\ \eqref{calibration}.
The window must be narrow compared with the energy scale of this variation, and wide enough to contain many levels.
We use the same relative half-width $h_0/E_v=0.3$ for all eight ensembles.
Figure~\ref{fig_calibration_window} shows how stable the coupling estimate is with respect to this choice.

To test the sensitivity of the calibration to $N$, we repeated the reduction for 47 realizations of R2--R4 selected because they were unstable in the full BdG calculation (dashed curves in Fig.~\ref{fig_spectral_profiles}).
Increasing the number of retained phonons from $146$--$161$ to $423$--$452$ with $h_0=0.3\,E_v$ left $N_w$ unchanged in all 47 realizations.
The absolute relative change in $\xi$ had a median of $0.93\%$ and a maximum of $1.07\%$.


\begin{thebibliography}{99}
\bibitem{note1} The indefinite $\sigma_z$ metric for Bogoliubov quasi-particles (coherent superposition of bosonic creation and annihilation operators $a^\dagger,a$) arises because if $b=ua+va^\dagger$ is to satisfy the bosonic commutation relation $[b,b^\dagger]=1$, one needs $|u|^2-|v|^2=1$, so $\langle\psi|\sigma_z|\psi\rangle=1$ for $\psi={u\choose v}$.
\bibitem{note2} For any translationally invariant level sequence with mean spacing $\delta$, the probability ${\cal E}(s)$ that a given interval of length $s$ is empty has the small-$s$ expansion $E(s)=1-s/\delta+{\cal O}(s^2)$. The probability that the distance $r$ from the origin to the nearest level exceeds $r$ equals ${\cal E}(2r)$, being the probability that the interval $(-r,r)$ is empty. Hence the probability density function for the nearest distance is $P(r)=-d{\cal E}(2r)/dr=2/\delta$ for $r\ll\delta$.
\end{thebibliography}
\end{document}